\documentclass[a4paper,USenglish,cleveref,numberwithinsect]{lipics-v2021}
\hideLIPIcs
\EventShortTitle{LICS 2027}
\usepackage{mathtools,booktabs,multirow,tikz}
\newcommand{\F}{\mathbb{F}}

\newcommand{\R}{\mathbb{R}}

\DeclareMathOperator{\End}{End}

\DeclareMathOperator{\diag}{diag}

\DeclareMathOperator{\rank}{rank}
\DeclareMathOperator{\im}{im}
\DeclareMathOperator{\tr}{tr}

\title{A Tight Dimension Bound for Counting Weisfeiler--Leman on Finite Groups}
\titlerunning{Counting Weisfeiler--Leman on Finite Groups}
\author{Minyu Chen}{School of Artificial Intelligence, Shenzhen Technology University, Shenzhen, China}{chenminyu@sztu.edu.cn}{https://orcid.org/0009-0006-3406-7520}{}
\author{Guoqiang Li}{School of Computer Science, Shanghai Jiao Tong University, Shanghai, China}{li.g@sjtu.edu.cn}{https://orcid.org/0000-0001-9005-7112}{}
\authorrunning{M. Chen and G. Li}
\Copyright{Minyu Chen and Guoqiang Li}
\begin{document}
\nolinenumbers
\maketitle
\begin{abstract}
In Version II of counting Weisfeiler--Leman, the initial color of a generating tuple determines the group. Hence dimension $\lceil\log_2 N\rceil$ suffices for groups of order $N$. For every odd prime $p$, we prove a matching $\Omega_p(\log N)$ lower bound on groups of class two and exponent $p$. This answers a question of Brachter and Schweitzer. Each short tuple reveals a consistent part of a globally inconsistent trace equation. A polynomial-time test on a single unordered multiplication table detects the discrepancy. Thus, fixed-point logic with counting fails to capture polynomial time on this class. The Latin square graphs of these group tables are strongly regular and require logarithmic WL dimension.

Combining two primes gives solvable groups and uncolored connected simple graphs of order $n$ for which polynomial calculus over every field and explicit real sums of squares require $n^{\Omega(\log n)}$ monomials. Over any fixed prime field ($\mathbb Q$ or $\F_q$ for a prime $q$), the same axioms admit polynomial-size dynamic refutations in any prescribed order using constant-width Boolean read-once oblivious algebraic branching programs. Under the same dynamic rules, sparse polynomial lines and multipliers still require $n^{\Omega(\log n)}$ distinct monomials.
\end{abstract}

\section{Introduction}

Can counting Weisfeiler--Leman (WL) identify every finite group in constant dimension? Brachter and Schweitzer~\cite{Brachter2020,Brachter2022} posed this question. In Version II, a tuple's initial color records the subgroup it generates, with each entry marked. The color of $(a,b)$ thus answers every word equation in $a,b$, including $ab=ba$ and $(ab)^3=1$.

Adjoining an element outside a subgroup at least doubles the subgroup's order. Thus $\lceil\log_2 N\rceil$ entries suffice to identify a group of order $N$ before refinement. For each $y$, replace each entry in turn by $y$. A round counts the resulting ordered vectors of colors with multiplicity. We prove a matching logarithmic lower bound even with unlimited rounds.

Class-two groups of odd prime exponent remained a central challenge for group isomorphism~\cite{GrochowQiao2021} after Babai's quasipolynomial algorithm for graph isomorphism~\cite{Babai2016}. Qiao and Zhang~\cite[Theorem~1.1 and Section~1.6]{QiaoZhang2026} report a polynomial-time algorithm for groups given by multiplication tables and single out WL for further study. Our lower bound holds on this class for every fixed odd prime $p$.

Cai, F\"urer and Immerman~\cite{CFI1992} hid a parity discrepancy from counting on graphs. We hide a trace discrepancy in a bilinear commutator, even though matching one element can constrain many matrix entries. The Latin square graphs of our tables inherit the WL bound. For proof size, a second encoding gives uncolored connected simple graphs on $M+13M^2$ vertices from groups of order $M$.

\subsection{Main results}

\paragraph*{Counting and definability.}
For some $c_p>0$ and arbitrarily large $N$, we give a pair of nonisomorphic class-two groups of order $N$ and exponent $p$ that agree in every round of counting group WL II through dimension $c_p\log N$ (Theorem~\ref{thm:wl}). In each group the center equals the derived group, and the center and central quotient both have dimension $\Theta(\log_p N)$ over $\F_p$. A polynomial-time test on a \emph{single unordered table} separates the pair. Thus fixed-point logic with counting (FPC) fails to capture polynomial time on this class (Theorem~\ref{thm:fpc}).

\begin{table}[ht]
\caption{Each column fixes one family. The class-two pairs use the eighteen matrices of Section~\ref{sec:blocks}. WL measures dimension. PC, sparse dynamic proofs and explicit real sums of squares (SOS) count distinct monomials. The last row counts bits over any fixed prime field. Sparse proofs and ROABPs use the same rules. Merged cells cover all characteristics $\chi$. Corollary~\ref{cor:latin} gives the WL bound for Latin square graphs on $N^2$ cells.}\label{tab:results}
\centering\small\renewcommand{\arraystretch}{1.15}
\begin{tabular*}{\linewidth}{@{\extracolsep{\fill}}lccc@{}}
\toprule
System & Class-two $p$-groups & Solvable $B\rtimes C_3$ & Port graphs\\
 & Order $N$ & Order $M$ & $n=M+13M^2$\\
\midrule
Counting group WL II & $\Theta_p(\log N)$ & $\Theta(\log M)$ & ---\\
PC and sparse, $\chi\ne p$ & $N^{\Theta_p(\log N)}$ & \multirow{2}{*}{$M^{\Theta(\log M)}$} & \multirow{2}{*}{$n^{\Omega(\log n)}$}\\
PC and sparse, $\chi=p$ & $N^{O_p(1)}$ & &\\
Explicit real SOS & $N^{\Theta_p(\log N)}$ & $M^{\Theta(\log M)}$ & $n^{\Omega(\log n)}$\\
Dynamic Boolean ROABP & $N^{O_p(1)}$ & $M^{O(1)}$ & $n^{O(1)}$\\
\bottomrule
\end{tabular*}
\end{table}

\paragraph*{Proofs on the same permutation bits.}
Each bit proposes the image of one element or vertex. On the class-two pairs polynomial calculus (PC) has constant degree in characteristic $p$. In every other characteristic the degree is $\Theta_p(\log N)$, as it is for real SOS (Propositions~\ref{prop:degree} and~\ref{prop:upper}). A restriction argument gives the separate size bound (Theorem~\ref{thm:size}). Two primes yield a solvable family hard over every field, still requiring logarithmic WL dimension (Theorem~\ref{thm:solv}). Group lower bounds allow all marked-subgroup exclusions. Theorem~\ref{thm:graph} transfers the size bounds to ordinary graph axioms.

Fix a prime field ($\mathbb Q$ or $\F_q$ with $q$ prime) and any one variable order. Allow explicit multipliers and replacement by functions equal on the entire Boolean cube. Represent each line and multiplier by a Boolean read-once oblivious algebraic branching program (ROABP) in that order. All three families admit polynomial-size refutations of width $O(p^3)$, taking $p=13$ in the two-prime case (Theorem~\ref{thm:upper}). If we keep the rules and list the monomials of each line and multiplier, the PC size lower bounds still hold (Corollary~\ref{cor:sparse}).

\subsection{Technical overview}\label{sec:overview}

\paragraph*{Which equations can a local test see?}
For $d\times d$ matrices over $\F_p$, Gaussian elimination immediately refutes
\[
       \partial U=\sum_{i=1}^8[A_i,U_i']=E_{11},
       \qquad [A,U]=AU-UA .
\]
Taking traces gives $0=1$. Pairing with $T$ by $\tr(T\,\cdot)$ gives coefficients $\Delta T=([T,A_i])_{i=1}^8$ and right side $T_{11}$. In particular, $T=0$ and $T=I$ give the same coefficients, all zero, but different right sides. Which answer can a local test use?

We choose eight matrices so that if all commutators have small rank, then $T$ differs from a scalar by a matrix of small rank. This gives each small query $\xi=\Delta T$ a unique low-rank representative $\kappa(\xi)$. Our answer is its $(1,1)$ entry. In particular $\kappa(0)=0$. If $\xi,\eta$ and $\xi+\eta$ are small, then $\kappa(\xi)+\kappa(\eta)-\kappa(\xi+\eta)$ is a scalar matrix of rank less than $d$. It vanishes, so the answers add.

The queries $\Delta E_{ii}$ rule out a global linear extension. Their coefficients sum to zero but their answers sum to one, so some partial sum must leave the ball. Give each query a formal symbol and impose only additions within the ball. The diagonal symbols now sum to a nonzero element in the kernel of evaluation. As the ball grows, precisely this line survives from the original kernel in the range of Theorem~\ref{thm:persistence}. Our lower bounds use the local addition law of Lemma~\ref{lem:kappa}, which holds over a wider range.

\paragraph*{Why does counting fail?}
Encode the unknown matrices as shears between coordinate spaces. Subspaces force the same matrix to occur in both terms of each commutator. Private alternating forms of distinct ranks let us recover these subspaces from the group table. A true isomorphism would solve the trace equation up to a nonzero scalar. On one table, asking instead for a suitable singular endomorphism of an intrinsic quotient detects which side carries the trace defect.

For each marked element we record its image and the linear tests needed to preserve multiplication. For a short tuple, even arbitrary linear combinations of these observations have low rank in each matrix. One parameter realizes the local answers. After seeing another element we can adjust the parameter without changing the old images.

To match the multiplicities of whole replacement vectors, however, we need \emph{one bijection before the new element is chosen}. The shears act additively and the observation map is constant along each orbit. We can thus adjust the parameter once per orbit. Each choice permutes its own orbit. Together these permutations give one bijection, although the witness to the marked isomorphism can vary by orbit.

\paragraph*{How can a degree argument control size?}
Outside characteristic $p$, expand an assignment bit in additive characters of the parameter. Within each coset of $\im\Delta$, local answers specify relative phases. Identifying characters up to those phases leaves one dimension per coset. These identifications restrict consistently to smaller balls, so cancellation in PC cannot create a new relation by returning to a smaller radius. The same phases give positive semidefinite rank-one blocks for real SOS.

A high-degree monomial can read one direction many times. We change the shears to put all multiplication error in one pairing. Each assignment now specifies rows or columns of individual parameter matrices in known directions. Charge a monomial by the maximum, over parameters, of the sum of the two direction-space dimensions. A small corner retains eight matrices encoding the original obstruction. Eight full-size matrices and two opposite shifts keep the remaining commutators surjective onto the trace-zero space after any one parameter is removed.

Restrict to $U=U^0+\iota Z$, where $U^0$ is uniform on $\ker\partial$ and $Z$ is free in the corner. Each component of $U^0$ is individually uniform. Prescribing many independent directions is unlikely even after taking a union over every $Z$. One restriction thus kills all costly monomials of a short proof. Surviving monomials have low-rank frequencies, and their column directions leave room to repair the trace outside the observed subspace.

\paragraph*{Why can a short proof still recover the trace?}
The primes $7$ and $13$ are both $1$ modulo three, so their fields admit scalars of order three. A common $C_3$ quotient forces one orientation across both layers. Either orientation interchanges the hard pair in exactly one layer. The lower-bound proof chooses the orientation exposing an obstruction outside the proof characteristic.

A short proof instead branches on the image of the quotient generator. Within a branch the original axioms certify the relevant subgroups. Projecting candidate images to an additive quotient yields linear equations across all rows. Even a singular solution must kill a direction on which every remaining candidate in one row is nonzero. A width-$p$ automaton tracks each linear equation modulo $p$ in any order, independently of the proof field. To add two equations the proof combines their tests with the test of the sum, then retains only the last test. This avoids listing the monomials of the intermediate functions.

\subsection{Related work}\label{sec:related}

\noindent\emph{Counting on groups.} Miller's $n^{\log n}$ technique~\cite{Miller1978} connects generator enumeration, Latin squares and graph isomorphism. Wilson's groups~\cite{Wilson2019} agree on the multisets of proper subgroup and quotient types. These profiles do not specify how to pair extensions of a marking. Brachter and Schweitzer~\cite{Brachter2020} distinguished their CFI groups in dimension three of Version II. Version I starts with equality and multiplication on entries. Low dimensions detect the center and terms of the derived series~\cite{Brachter2022}. Brachter~\cite[Lemma~6.2.1]{BrachterThesis} transferred two-dimensional WL indistinguishability of commuting graphs to the group test for class-two groups of exponent $p$. Grochow and Levet~\cite{GrochowLevet2026} proved a logarithmic lower bound for count-free WL on abelian groups, where counting elements of each order suffices. We match replacement vectors with multiplicity. Independently, Liston~\cite{Liston2026} proved a logarithmic lower bound for counting group WL Versions~I and~II on class-two groups of exponent three with center equal to the derived subgroup of order~$27$, using random representations of the three-arrow Kronecker quiver, almost split sequences and a character-sum transfer. Our construction holds for every odd prime~$p$ via a commutator trace obstruction, yields a polynomial-time single-table test separating FPC from polynomial time, and extends to Latin square graphs, all-characteristic PC and explicit real SOS monomial bounds, and dynamic Boolean ROABP refutations. Dawar and Vagnozzi~\cite{DawarVagnozzi2022,VagnozziThesis} relate WL on groups to WL on their Latin square graphs. Dbouk et al.~\cite[Corollary~1.1 and Theorem~1.3]{DboukEtAl2026} bound WL dimension on strongly regular graphs by $O(\log n)$, with a matching lower bound on rigid graphs. The graphs in Corollary~\ref{cor:latin} admit all row translations $(a,b)\mapsto(ga,b)$.

\noindent\emph{Tables and tensors.} Alternating matrix space isometry handles class-two groups of odd prime exponent~\cite{Brooksbank2020}. Sun obtained time $N^{O((\log N)^{5/6})}$ for this case~\cite{Sun2023} and reported $N^{o(\log N)}$ for class two~\cite{Sun2026}. Galesi et al.~\cite{Tensor2023} proved linear degree lower bounds for PC and real SOS on cubic tensor isomorphism. Their variables encode basis-change entries. Our bits specify whole vector images, essential to Lemma~\ref{lem:kill}.

\noindent\emph{Degree and size.} On graphs, WL dimension and characteristic-zero PC degree agree up to constant factors~\cite{Dawar2021,GGPP2019}. Infeasibility at Lasserre level $d$ implies infeasibility at Sherali--Adams level $O(d)$~\cite{Atserias2023}. Homomorphism counts characterize Lasserre feasibility~\cite{Roberson2024}. Berkholz and Grohe~\cite{Berkholz2015,Berkholz2017} combined moduli to prove linear PC degree lower bounds simultaneously over all prime fields. SOS also requires linear degree~\cite{ODonnell2014}. For $\mathbb Q$ or a fixed finite field, Gr{\"a}del et al.~\cite[Theorem~6.3]{GGPP2019} proved exponential PC size lower bounds for graph isomorphism with bounded color classes under any FPC interpretation using linearly many variables. Our $n^{\Omega(\log n)}$ bound holds for one family of uncolored port graphs over every field. With all $n^2$ permutation bits, logarithmic degree alone gives no useful size bound~\cite{Impagliazzo1999,Atserias2019}. Buss et al.~\cite{Buss2001} used roots of unity for modular Tseitin contradictions. Bonacina et al.~\cite{BGL2023} lift degree to size via gadgets in Fourier encodings. We use a single homogeneous restriction.

\noindent\emph{Proof representations.} Atserias et al.~\cite[Theorem~7]{AKV2004} simulated Gaussian calculus for ternary equations over $\F_2$ by ordered binary decision diagrams in every order. Building on ordered formulas~\cite{Tzameret2011}, Forbes et al.~\cite[Corollary~A.5]{Forbes2021} separated sparse PC from tree-like ROABP-PC for subset sum in characteristic zero. Hakoniemi et al.~\cite{Hakoniemi2026} give static ROABP-$\mathrm{IPS}_{\rm LIN}$ width lower bounds for certain CNFs and polynomial width for Tseitin in every order. We derive modular rows from uncolored tables and handle both odd moduli in one order and field. Our companion paper~\cite{ChenLi} combines bidirectional tests with Hall's criterion after enumerating maps on the commutator subgroup, at cost $p^{c^2}$ for rank $c$. Here $c=\Theta(\log_p N)$. Additive extension excludes a whole row without this enumeration.

\section{A radius-\texorpdfstring{$s$}{s} presentation and the persistent trace kernel}
\label{sec:rank}

Fix an odd prime $p$ and write $k=\F_p$. We measure a tuple
$\xi\in\mathcal D=M_d(k)^t$ by $|\xi|=\max_i\rank(\xi_i)$. This cost is
subadditive, but a ball of a given radius need not be closed under addition.
For $L\le\mathcal D$, let $Q_s(L)$ be the $k$-space with one generator
$[\xi]$ for each $\xi\in L$ of cost $|\xi|\le s$, subject to
\[
 [0]=0,\qquad [a\xi]=a[\xi],\qquad [\xi+\eta]=[\xi]+[\eta]
\]
whenever all displayed arguments lie in the ball and $a\in k$. Let $D_s$ be the
kernel of $\epsilon_s:Q_s(L)\to L$, $[\xi]\mapsto\xi$. A function respecting
all these relations extends linearly to $L$ exactly when its induced functional
kills $D_s$, since it then factors through $\im\epsilon_s$ and extends on a
complement. Componentwise rank-preserving linear equivalences transport these
presentations. Increasing the radius from $s$ to $v$ sends each symbol to the
same symbol, giving maps on presentations and kernels, possibly losing classes.
Indeed $D_d=0$ since all sums are then allowed. We ask what survives at $v$.

We use the commutator $[T,A]=TA-AT$ to make the distance of $T$ from the
scalars visible in a bounded number of ranks. The constant $16$ below makes
the set of low-rank outputs small enough for a union bound with eight matrices.

\begin{lemma}[Rank comparison]\label{lem:comparison}
For $d\ge2$ there are eight matrices $A_i\in M_d(k)$ such that
\begin{equation}\label{eq:comparison}
 \Delta T=([T,A_i])_i,\qquad
 \min_{\lambda\in k}\rank(T-\lambda I)\le16|\Delta T|\qquad(T\in M_d(k)).
\end{equation}
\end{lemma}
\begin{proof}
Fix a nonscalar $T$ and let $j>0$ be the minimum in \eqref{eq:comparison}. The centralizer of $T$ has codimension at least $dj/2$.
Extension to an algebraic closure preserves the rank of the defining equations.
Jordan blocks of sizes $b_i$ for one eigenvalue contribute
$\sum_{i,l}\min(b_i,b_l)=\sum_{h\ge1}\#\{i:b_i\ge h\}^2$
to the dimension. Indeed a map intertwining blocks $i,l$ is determined by
the image of a cyclic generator, any vector in the kernel of the $b_i$-th
power of the target nilpotent part. This kernel has dimension $\min(b_i,b_l)$.
For distinct eigenvalues the corresponding operator on the target is invertible,
so the map is zero. Bounding one factor of
each square by the maximum geometric multiplicity bounds the dimension by $d$
times that maximum. Over $k$ the multiplicities are at most $d-j$, and outside
$k$ at most $d/2$ by Frobenius conjugacy. Thus the codimension is at least
$d\min(j,d/2)\ge dj/2$.

For uniform $A$, $[T,A]$ is uniform on the image of the commutator map,
of dimension at least $dj/2$. The cutoff $j/16$ leaves at most $p^{dj/8}$
matrices, by factoring through $k^{\lfloor j/16\rfloor}$. For eight independent trials
the probability that all ranks are this small is therefore at most
$(p^{dj/8-dj/2})^8=p^{-3dj}$. There are at most $p^{1+2dj}$ possible $T$
(choose the scalar and factor the difference). The failure probability is
at most $\sum_{j\ge1}p^{1-dj}=p/(p^d-1)<1$.
\end{proof}

Now allow any fixed number $t$ of matrices satisfying \eqref{eq:comparison}.
Put $L=\im\Delta$. Use $\langle T,S\rangle=\tr(TS)$ and its direct sum,
both nondegenerate by testing matrix units. For $U=(U_i')_i\in\mathcal D$,
cyclicity gives
\[
 \langle\Delta T,U\rangle=\sum_i\tr\big(T[A_i,U_i']\big)
 =\langle T,\partial U\rangle,\qquad \partial U=\sum_i[A_i,U_i'] .
\]
Since $\ker\Delta=kI$, we get $\im\partial=(kI)^\perp=\{T:\tr(T)=0\}$
even when $p\mid d$.

The next two cutoffs account for three lifts in an addition ($48=3\cdot16$)
and the two terms of a commutator of a lift ($32=2\cdot16$).
\begin{lemma}\label{lem:kappa}
For $48v<d$, every $\xi\in L$ of cost at most $v$ has a unique lift
$\kappa(\xi)$ under $\Delta$ of rank at most $16|\xi|$. This gives a linear
map $\kappa:Q_v(L)\to M_d(k)$.
\end{lemma}
\begin{proof}
Subtract a minimizing scalar from any lift using \eqref{eq:comparison}.
Two choices differ by a scalar matrix of rank at most $32v$, hence agree.
The error in any allowed addition is scalar of rank at most $3\cdot16v<d$,
hence zero. Scaling respects the bound and uniqueness gives homogeneity.
\end{proof}

\begin{theorem}[One-dimensional persistence]\label{thm:persistence}
If $2\le s$, $32s\le v$ and $48v<d$, then $\im(Q_s\to Q_v)\cong M_d(k)$ and
$\im(D_s\to D_v)$ is the line generated by $\sum_{i=1}^d[\Delta E_{ii}]$.
\end{theorem}
\begin{proof}
The map $(x,y)\mapsto[\Delta(xy^\top)]$ is bilinear already in $Q_2$,
since varying one argument at a time involves only matrices of rank at most
one and commutators of rank at most two. Expanding both arguments in the coordinate basis gives the linear map
$\iota:M_d(k)\to Q_v$ sending $E_{ij}$ to $[\Delta E_{ij}]$ through $Q_2$,
with $\iota(xy^\top)=[\Delta(xy^\top)]$. Every nonzero rank-one matrix has
nonzero image under $\Delta$, so it is its own chosen lift. Hence
$\kappa\iota$ is the identity on a spanning set. For $|\xi|\le s$ decompose
$\kappa(\xi)$ into at most $16s$ rank-one summands. The images of all partial
sums have cost at most $32s$, allowing successive additions in $Q_v$.
Thus $[\xi]=\iota\kappa(\xi)$ there, proving the first assertion. On this
image $\epsilon_v\iota=\Delta$ has scalar kernel in $M_d(k)$, and $\iota(I)$
comes from the indicated sum in $D_2$ since $\Delta I=0$.
\end{proof}

Set $E=E_{11}$ to detect the generator even when $\tr(I)=0$. Define
\begin{equation}\label{eq:theta}
       \theta(\xi)=\tr(E\kappa(\xi))\qquad(\xi\in L,\ 48|\xi|<d).
\end{equation}
Uniqueness makes the definition independent of the radius. Under the hypotheses of
Theorem~\ref{thm:persistence}, the values on $\Delta E_{ii}$ sum to one. No $U$ realizes
$\theta(\xi)=\langle\xi,U\rangle$ even on the radius-two ball, since these pairings sum
to $\langle\Delta I,U\rangle=0$. We next realize $\theta$ on all observations of a short tuple at once.

\section{Uncolored class-two \texorpdfstring{$p$}{p}-groups and counting group WL}\label{sec:groups}

The two paths in Table~\ref{tab:subspaces} apply $A_\ell$ and $U'_\ell$ in opposite orders.
A diagonal forces both to use the same $U'_\ell$. Private alternating forms of distinct ranks label the subspaces.

\subsection{Encoding the equation by subspaces}

On the dual side put $\mathcal X=kz\oplus V_*$, $V_*=X_0\oplus P\oplus Q$.
Both $P$ and $Q$ are sums of $2t$ copies of $X_0=k^d$. Pair their $i$th blocks as $T_i=P_i\oplus Q_i$.
\begin{equation}\label{eq:veta}
\begin{aligned}
 p_0(x)&=(x,A_1x,\ldots,x,A_tx),&
 \pi(q)&=\sum_{\ell=1}^t(A_\ell q_{2\ell-1}-q_{2\ell}),\\
 \sigma(x)&=(0,-x,0,\ldots,0)\in Q,&
 v_\eta(x)&=(x,p_0(x),\sigma(\eta Ex)),\quad \eta\in\{0,1\}.
\end{aligned}
\end{equation}
The map $p_0$ supplies the $t$ pairs and $\pi$ sums their contributions. Its section $\sigma$ uses only $Q_2$, with $\pi\sigma=I$. Only the last coordinate of $v_\eta$ changes between the groups.

Fix a numbering of the $a_0=11t+3$ spaces $U_i$ in Table~\ref{tab:subspaces}, counting repetitions ($201$ for $t=18$ in Section~\ref{sec:blocks}). The graph $\Gamma_{1i}(B)$ places $u,Bu$ in blocks $1,i$ of its summand.

\medskip
\noindent\begin{minipage}{\linewidth}
\captionsetup{type=table}\caption{One pair contributes $A_\ell U'_\ell x-U'_\ell A_\ell x$.
Testing the diagonal on $((u,0),(u,0))$ forces equal $Q$-outputs for every $u$, so the shaded maps agree. Each graph pair gives two spaces. Unlisted coordinates vanish. Free $Q$ entries in the $P$ graphs allow arbitrary shears.}\label{tab:subspaces}
\centering
\begin{tikzpicture}[x=1pt,y=1pt,>=stealth,
  every node/.style={inner sep=2pt},
  route/.style={->,line width=.55pt},
  op/.style={fill=white,inner sep=1.6pt}]
  \filldraw[fill=black!8,draw=black!50,rounded corners=3pt]
    (101,-21) rectangle (135,21);
  \node (source) at (0,0) {$x$};
  \node (p1) at (66,12) {$x$};
  \node (p2) at (66,-12) {$A_\ell x$};
  \node (q1) at (173,12) {$U'_\ell x$};
  \node (q2) at (173,-12) {$U'_\ell A_\ell x$};
  \node[font=\footnotesize] at (66,24) {$P_{2\ell-1}$};
  \node[font=\footnotesize] at (66,-24) {$P_{2\ell}$};
  \node[font=\footnotesize] at (173,24) {$Q_{2\ell-1}$};
  \node[font=\footnotesize] at (173,-24) {$Q_{2\ell}$};
  \node[circle,draw,inner sep=.2pt,minimum size=13pt] (sum) at (267,0) {$+$};
  \node[anchor=west] (out) at (295,0) {$[A_\ell,U'_\ell]x$};
  \draw[route] (source.east) -- (13,0) -- (22,12) -- node[op] {$I$} (p1.west);
  \draw[route] (13,0) -- (22,-12) -- node[op] {$A_\ell$} (p2.west);
  \draw[route] (p1.east) -- (q1.west);
  \draw[route] (p2.east) -- (q2.west);
  \node[op,fill=black!8] at (118,12) {$U'_\ell$};
  \node[op,fill=black!8] at (118,-12) {$U'_\ell$};
  \draw[route] (q1.east) -- (245,12) -- (sum.north west);
  \draw[route] (q2.east) -- (245,-12) -- (sum.south west);
  \node[op] at (222,12) {$A_\ell$};
  \node[op] at (222,-12) {$-I$};
  \draw[route] (sum.east) -- (out.west);
\end{tikzpicture}\par\smallskip
\small
\begin{tabular*}{\linewidth}{@{\extracolsep{\fill}}llr@{}}
\toprule
Role & Subspaces ($1\le\ell\le t$) & Count\\
\midrule
Separate summands & $kz,\ V_*$ & $2$\\
Allow shears & $T_i,\ Q_i$ for each $i$ & $4t$\\
Synchronize ($i>1$) & $\Gamma^P_{1i}(I)\oplus Q_1\oplus Q_i,\ \Gamma^Q_{1i}(I)$ & $4t-2$\\
Impose commutation & $\Gamma^P_{12}(A_\ell)\oplus Q_1\oplus Q_2,\ \Gamma^Q_{12}(A_\ell)$ & $2t$\\
Pair the shears & diagonal in $T_{2\ell-1}\oplus T_{2\ell}$ & $t$\\
Read output & $U_c=X_0\oplus\ker\pi,\ \mathcal X$ (twice) & $3$\\
\bottomrule
\end{tabular*}
\end{minipage}\par\medskip

A linear $g$ with $gU_i\subseteq U_i$ for all $i$ acts by a scalar on $kz$ and on $V_*$ has the form
\begin{equation}\label{eq:normal}
 (x,p',q)\longmapsto (Dx,\alpha p',\delta q+R_U p'+Fx),\qquad
 R_U=\diag(U_1',U_1',\ldots,U_t',U_t').
\end{equation}
Invariance of $T_i,Q_i$ gives triangular blocks. The identity graphs synchronize the diagonal blocks on $P$ and on $Q$ separately. The $A_\ell$ graphs force commutation with all $A_\ell$, hence scalar blocks by \eqref{eq:comparison}. Pairing the shears gives $\pi R_U p_0=\partial U$. Since $gX_0\subseteq U_c$, we have $F(X_0)\subseteq\ker\pi$. Conversely, these conditions suffice for arbitrary $D\in\End(X_0)$ and $U_\ell'$ (Appendix~\ref{app:normal}).

\subsection{Intrinsic recovery and nonisomorphism}

For each $U_i$ with basis $(u_{ij})_j$ take a private copy $F_i$ with basis
$(f_{ij})_j$ and a space $H_i$ of dimension $2i$ with a full-rank
$\omega_i\in\bigwedge^2 H_i$. The distinct even ranks identify the indices using
at most $2a_0$ witnesses. Put
\[
 \mathcal E=\mathcal X\oplus\bigoplus_i(F_i\oplus H_i),\qquad
 C_i=\sum_j u_{ij}\wedge f_{ij}+\omega_i .
\]
Set $V=\mathcal E^*$ and $W=k^{a_0}\oplus(k^d)^*$ with private basis vectors
$c_i$ in the first summand. Define $\beta_\eta:\bigwedge^2 V\to W$ by
$\beta_\eta^*(b,x)=\sum_i b_i C_i+v_\eta(x)\wedge z$.
Since $p$ is odd we may put
\[
 G_\eta=V\oplus W,\qquad
 (u,a)(w,b)=(u+w,a+b+\tfrac12\beta_\eta(u,w)).
\]
Bilinearity gives associativity since each bracketing contributes half the
sum of the three ordered pairings. Alternation gives inverses by negation
and powers by scalar multiplication. The commutator is $\beta_\eta(u,w)$,
the difference of the two central cross terms. Its values span $W$ since
$\beta_\eta^*$ is injective. In fact restricting a vanishing form to $H_i^*$
forces $b_i=0$, and the $X_0\wedge kz$ component then forces $x=0$.
The common radical is zero.
A radical vector pairs to zero against $F_i^*$ for a full-space index,
so its $\mathcal X^*$ coordinate vanishes. Testing against $H_i^*$ for each $i$
kills its $H_i^*$ coordinate by nondegeneracy. Finally, testing against
$\mathcal X^*$ kills every $F_i^*$ coordinate by independence of $(u_{ij})_j$.
Thus $Z(G_\eta)=G_\eta'=W$, the class is two and the exponent $p$. We have
$\dim V=\Theta(d)$ and $\dim W=d+a_0=\Theta(d)$ for fixed $t$, so the common
order is $N=p^{\Theta(d)}$.

To recover the indices from the table we may
even allow an extra elementary abelian central $p$-factor. Write $\widehat G_\eta$
for the resulting group, $Z$ for its center, $a_X$ for the $\mathcal X^*$
coordinate of $a$. For $0\ne c\in Z$ put
$J_c=\{a:[a,\widehat G_\eta]\subseteq\langle c\rangle\}$ and let $r(c)$ be the rank
of the commutator on $J_c/Z$ in units of $c$. We claim
\begin{equation}\label{eq:private}
 r(c)=\begin{cases}2i&kc=kc_i,\\0&\text{otherwise},\end{cases}
 \qquad J_{c_i}/Z=F_i^*\oplus H_i^* .
\end{equation}
Indeed, if $a_X\ne0$, the two full-space copies yield independent commutator values
by testing their separate $F_j^*$, so $a$ belongs to no $J_c$. With $a_X=0$,
a nonzero $H_i^*$ coordinate forces $kc=kc_i$ by pairing within that block.
For this line, testing against $\mathcal X^*$ forces all $F_j^*$ coordinates
with $j\ne i$ to vanish, and both indicated summands are allowed.
Only $H_i^*$ pairs internally. For all other lines the possible inputs lie
in $\bigoplus_i F_i^*$ and pair to zero.

Consequently $J_i=J_{c_i}$ and $Z_0=\langle c_1,\ldots,c_{a_0}\rangle$ are intrinsic,
as are the following subgroups (here $D_i$ is indexed by subspaces, independently
of the radius kernels in Section~\ref{sec:rank}).
\begin{equation}\label{eq:directions}
\begin{aligned}
 D_i&=C_{\widehat G_\eta}(J_i)J_i=\{a:a_X|_{U_i}=0\},\\
 D_{\rm lab}&=\{a:[a,\widehat G_\eta]\subseteq Z_0\}
               =\{a:a_X|_{kz+v_\eta(k^d)}=0\}.
\end{aligned}
\end{equation}
Indeed centralizing $J_i$ requires vanishing on $U_i$ and zero $H_i^*$
coordinate, which multiplication by $J_i$ restores freely. Modulo $Z_0$
the forms are precisely $v_\eta(x)\wedge z$, with common radical given by
the second restriction.

Write $S_\eta=kz+v_\eta(k^d)$. We will use the same trace calculation in three directions. If $g$ preserves the $U_i$ by inclusion and $gS_\eta\subseteq S_\tau$, then $gv_\eta(x)=v_\tau(y)$ since $g$ preserves $V_*$. The first $P$ block gives $y=\alpha x$. Applying $\pi$ on $Q$ and taking traces gives
\begin{equation}\label{eq:transport}
 \partial U=(\tau\alpha-\eta\delta)E,\qquad \tau\alpha=\eta\delta .
\end{equation}
The identity holds even for singular maps. Taking duals reverses the roles of source and target. We will use $S_0\to S_1$ to rule out an isomorphism, $S_\eta\to S_\eta$ to test one table, and $S_1\to S_0$ to refute a proposed matching.

\begin{proposition}\label{prop:noniso}
The groups $G_0$ and $G_1$ are nonisomorphic as uncolored groups.
\end{proposition}
\begin{proof}
An isomorphism $G_1\to G_0$ preserves the kernel $a_X=0$ by a full-space index, inducing a linear isomorphism of the quotients $\mathcal X^*$. By \eqref{eq:directions}, taking annihilators gives an invertible dual map preserving every $U_i$ and sending $S_0$ to $S_1$. Equation~\eqref{eq:transport} forces $\alpha=0$, contradicting \eqref{eq:normal}.
\end{proof}

\subsection{One bijection for all replacements}

For WL we can change the shear when extending a tuple, provided we retain every
old image. We must still pair all possible extensions by a single bijection.

For $U\in\mathcal D$ fix $z$ and take $D=I$, $\alpha=\delta=1$ and
$F=\sigma\partial U-R_U p_0$ in \eqref{eq:normal}. Then $\pi F=0$ and $h_U=I+N_*(U)$, where $N_*(U)$ maps into $Q$ and kills $Q$. The restrictions $\Lambda_i(U)=N_*(U)|_{U_i}$ satisfy $\Lambda_i(U)\Lambda_i(U')=0$ for all $U,U'$. On $F_i$ use the inverse transpose $I-\Lambda_i(U)^\top$ and fix $H_i$. This preserves $C_i$ by duality. Products of two increments vanish in either order, hence also after transposition.

On $V$ the transpose is $I+N(U)$ with $N$ linear and $N(U)N(U')=0$.
Thus $T(U)=I-N(U)$ acts additively on $V$ since $T(U)T(U')=T(U+U')$.
For $x\in V$ put $\ell_x=x\circ\sigma$, unchanged by this action since $Q$
is fixed pointwise on the dual side. The minus sign matches \eqref{eq:theta}.
Indeed the two terms involving $R_U p_0$ cancel, giving
\[
 h_{-U}v_1(w)=v_0(w)+\sigma((E-\partial U)w).
\]
Thus if each input $x$ satisfies
\begin{equation}\label{eq:local}
                         \ell_x(E-\partial U)=0 ,
\end{equation}
the difference of the pulled-back and original label forms on $x,y$ is
$\ell_x(E-\partial U)w\cdot y(z)-\ell_y(E-\partial U)w\cdot x(z)=0$
for every $w$. Bilinearity extends this equality to the entire span. On this span times
$W$, the map $(x,b)\mapsto(T(U)x,b)$ therefore preserves the product and is
injective, giving an isomorphism on the marked generated subgroups.

We record both the image increment and the row needed to test \eqref{eq:local}. Put
\begin{equation}\label{eq:cost}
           O_x(U)=(N(U)x,\ell_x\partial U),\qquad B_0=6(1+a_0)+2 .
\end{equation}
On $(x_0,p',q)\in V_*$ the increment of $h_U$ in $Q$ is
$R_U p'+\sigma(\partial U)x_0-R_U p_0(x_0)$. Each of the three terms uses $U_\ell'$ twice. For a fixed input and output functional, one occurrence gives $b^\top U_\ell'a=\tr(ab^\top U_\ell')$, with coefficient of rank at most one. Restricting by a fixed inclusion and left inverse, or transposing, changes only $a,b$. Thus a scalar reading of $O_x$ costs at most six per matrix on the common block, six per $F_i$ and two for $\ell_x\partial U$, even when $x$ meets every block (Appendix~\ref{app:cost}).
Crucially, $O_{T(U)x}=O_x$ as linear maps since $N(U')N(U)=0$ for every
$U'$ and $\ell_x$ is invariant.

Set $k_*=\lfloor d/(64B_0)\rfloor$ to stay strictly below $d/48$ in total
cost. For a tuple $\mathbf x$ of at most $k_*$ inputs, suppress central coordinates and put
\[
 M_{\mathbf x}=\bigcap_{x\in\mathbf x}\ker O_x,\qquad
 D_{\mathbf x}=M_{\mathbf x}^\perp,\qquad H_{\mathbf x}=D_{\mathbf x}\cap L .
\]
Here $D_{\mathbf x}$ collects all linear readings of the observations, and $H_{\mathbf x}$ consists of those in $L$. Every element of $D_{\mathbf x}$ costs at most $|\mathbf x|B_0$ by summing
the dual images. Thus $\theta$ is linear on $H_{\mathbf x}$, and we call
$U$ compatible if
\begin{equation}\label{eq:adapted}
         \langle\xi,U\rangle=\theta(\xi)\qquad(\xi\in H_{\mathbf x}).
\end{equation}
\begin{lemma}\label{lem:orbit}
Every tuple within the bound admits a compatible parameter. Each such
parameter induces a marked subgroup isomorphism and remains compatible upon
deletion. If the length is less than $k_*$, its point images extend to one
bijection of the underlying sets for which every one-point extension has a
compatible parameter.
\end{lemma}
\begin{proof}
Extend $\theta|_{H_{\mathbf x}}$ to $\mathcal D$ and use nondegeneracy to
obtain $U$. Deletion only shrinks $H_{\mathbf x}$. For each column $w$ and
each input $x$ we have $\langle\Delta(w\ell_x),U\rangle=\ell_x\partial U w$
by adjointness. This reading of $O_x$ gives $\Delta(w\ell_x)\in H_{\mathbf x}$.
Its lift is $w\ell_x$, so \eqref{eq:adapted} yields
$\ell_x\partial U w=\ell_x E w$, proving \eqref{eq:local}.

When $\mathbf y$ extends $\mathbf x$ within the bound, the correction
$\theta-\langle-,U\rangle$ on $H_{\mathbf y}$ vanishes on
$H_{\mathbf y}\cap D_{\mathbf x}=H_{\mathbf x}$. Extend it by zero on
$D_{\mathbf x}$ and then arbitrarily to $\mathcal D$. Its representative
$U'-U\in D_{\mathbf x}^{\perp}=M_{\mathbf x}$ gives a compatible $U'$.
In particular $N(U')x=N(U)x$ for every old $x$, retaining every old image.

For $|\mathbf x|<k_*$ extend by one representative of each $T$-orbit
separately. The chosen $U'$ works for every point of that orbit because
the observation is constant there. Each $T(U')$ permutes its assigned
orbit, so these choices together with identity on $W$ give a single
full-group bijection preserving all old images. Any new point, or any
target point taken back along this bijection, has the witness chosen
for its orbit.
\end{proof}

\begin{theorem}\label{thm:wl}
For fixed $t$ and odd prime $p$, counting group WL Version II cannot distinguish
$G_0,G_1$ in any number of rounds in dimension $m$ if $m+1\le\lfloor d/(64B_0)\rfloor$.
The required dimension is $\Theta_p(\log N)$ for $t=8,18$.
\end{theorem}
\begin{proof}
In dimension $m$ the initial color records the marked generated subgroup.
Each update retains the old color and records the multiset over points $y$ of
the ordered $m$ replacement colors obtained with that same $y$~\cite{Brachter2020}.
For $m+1\le k_*$, call two tuples paired if some compatible $U$ sends the
first to the second via $T(U)$ and the identity on $W$. Paired tuples agree
initially by \eqref{eq:local}. If all such pairs agree at one round, the
single bijection in Lemma~\ref{lem:orbit} pairs every $y$,
and adding it before deleting any one old point gives compatible replacements.
Thus the full vectors agree and so do the updated colors. Starting at the
empty tuple and applying a bijection at each prefix pairs all $m$-tuples
bijectively, proving equality of color distributions. This covers the weaker
atomic initial colors of Version I as well. The order of growth is sharp
for Version II since each new generator outside the current subgroup at
least doubles its order, and a generating tuple of length at most
$\lceil\log_2 N\rceil$ identifies the group by its initial color.
\end{proof}

\subsection{A polynomial-time property of a single table}

Unbounded WL dimension alone gives no efficient decision procedure separating the pairs. We can, however, recognize the trace defect using endomorphisms of just one quotient.

\begin{theorem}\label{thm:fpc}
For every fixed odd prime $p$, there is a polynomial-time property of unordered groups of class two and exponent $p$ that separates $G_0$ from $G_1$ and is not definable in FPC over the multiplication relation.
\end{theorem}
\begin{proof}
Fix $t$ (either $8$ or $18$) and the numbering in Table~\ref{tab:subspaces}. The numbering is fixed across input sizes. The test needs neither $d$ nor the matrices $A_i$. On an arbitrary group in this class compute $J_c$ for each generator $c$ of a central line and
$r(c)=\log_p[J_c:J_c\cap C_G(J_c)]$, since the intersection modulo the center is the radical. Require exactly one line of each rank $2i$ for $1\le i\le a_0$. Use these lines in order to compute $J_i,Z_0,D_i,D_{\rm lab}$ by the group definitions in \eqref{eq:directions}. Here $J_c,D_{\rm lab}$ are preimages of centers modulo $\langle c\rangle,Z_0$, respectively. Each $D$ contains the center and is normal. Require $D_f$ for one fixed full-space index $f$ to lie in all the others. Reject on any failed requirement.

In the elementary abelian quotient $A=G/D_f$ denote images by bars and
use subscripts $Q_1,T_1$ for the corresponding indices. Among endomorphisms
preserving all $\overline D_i,\overline D_{\rm lab}$ by inclusion, let
$\mathcal B$ consist of those with $T(A)\subseteq\overline D_{Q_1}$.
Accept exactly when
\[
 \dim\mathcal B >
 \dim\{T\in\mathcal B:T(\overline D_{Q_1})\subseteq\overline D_{T_1}\}.
\]
Compute subgroups by table enumeration and closure. Build a basis of $A$ by
extending the generated subgroup. Each inclusion gives linear equations
by testing basis images against an annihilator. Elimination computes both
dimensions in polynomial time, independently of the chosen basis.

On $G_\eta$ the checks pass and $A=\mathcal X^*$. For $T\in\mathcal B$, taking annihilators shows that $g=T^\top$ preserves all $U_i,S_\eta$. A witness to strict inequality has $gQ_1=0$ and $gT_1\nsubseteq Q_1$, hence $\delta=0$ and $\alpha\ne0$. For $\eta=1$ this contradicts \eqref{eq:transport} with $\tau=\eta$. For $\eta=0$ the projection killing $Q$ and fixing $kz,X_0,P$ works.

By the finite-variable translation~\cite[Lemma~3.2]{FPCLogic}, every FPC sentence is equivalent to an infinitary counting sentence with a fixed number of variables. For large $d$ this number is at most $k_*$. Compatible tuples agree on atoms by the marked isomorphism. They agree on arbitrary conjunctions and negations by induction and on counting quantifiers by deleting the reused position and pairing all choices by Lemma~\ref{lem:orbit}. Thus the two groups agree on the sentence but differ on the test.
\end{proof}

\subsection{A consequence for strongly regular graphs}

\begin{corollary}\label{cor:latin}
For each fixed odd prime $p$ there are infinitely many pairs of nonisomorphic strongly regular graphs on $n=N^2$ vertices requiring $\Omega_p(\log n)$ dimensions of counting graph WL.
\end{corollary}
\begin{proof}
Apply the Latin square transfer~\cite[Section~4.5]{VagnozziThesis} to the tables of $G_0,G_1$. Join distinct cells $(a,b)$ sharing a row, column or symbol $ab$. Lines of different types meet once. The degree is $3(N-1)$. Adjacent cells have $N-2$ common neighbors on their line and two cross intersections off it. Nonadjacent cells have six, one per ordered pair of distinct types. These intersections are distinct since different cells share at most one line.

For $N>4$ the $N$-cliques recover the lines. Given two clique points on a line, at most two clique points lie off it, and any such point meets only two on it. Disjointness recovers the three parallel classes. An isomorphism thus permutes roles. Writing the triples as $(a,b,(ab)^{-1})$, cyclic shift and reversal with inversion preserve product one and realize all role permutations. Restoring roles gives bijections with $f(a)g(b)=h(ab)$. Setting either argument to the identity yields $h(ab)=h(a)h(1)^{-1}h(b)$, so $h(1)^{-1}h(-)$ is a group isomorphism, impossible here.

For $m\ge2$ with $2(m+1)\le k_*$, pair a new cell by two applications of Lemma~\ref{lem:orbit}. Choose the first bijection and, for each first coordinate, a second bijection. Together they give a bijection of the two cell sets. The joint marking preserves all three equalities, including equality of products. Deleting both coordinates of an old cell gives each replacement. The round induction of Theorem~\ref{thm:wl} gives equal colors. Pairing prefixes from the empty tuple gives equal multiplicities.
\end{proof}

\section{All-characteristic PC and explicit real SOS monomial lower bounds}\label{sec:lower}

A degree bound limits the number of factors in a monomial. A size bound must also handle a proof containing a few monomials of arbitrarily high degree. We first give a Fourier argument for degree, then show how to use it after a single restriction of the entire proof.

\subsection{Permutation axioms and proof measures}\label{sec:systems}
Use bits $X_{a,b}$ for images $a\mapsto b$, with $X^2=X$, row and column sums one, and products of distinct bits in a row or column zero. For groups set $X_{a,a'}X_{b,b'}X_{c,c'}=0$ if exactly one of $ab=c,\ a'b'=c'$ holds. For graphs forbid assignment pairs disagreeing on adjacency. Group lower bounds also allow as a zero axiom any assignment monomial failing the marked subgroup test, charged at its actual cost.

Polynomial calculus (PC)~\cite{Clegg1996} over $F$ derives $1$ from the equations written with right side zero, by linear combination and multiplication by one variable. Measure maximum degree and distinct monomials across all lines. The lower bounds allow Boolean multilinearization. An equality SOS refutation over $\R$ is an identity $-1=\sum_i f_i^2+\sum_j h_jP_j$ with axioms $P_j=0$. Measure ordinary product degree before cancellation and count distinct monomials in the explicit bases $f_i$, multipliers $h_j$ and used axioms $P_j$, without expanding squares.

\subsection{A Fourier invariant that survives cancellation}\label{sec:fourier}
Suppose $\operatorname{char} F\ne p$. Adjoin a primitive $p$th root $\omega$ if necessary, preserving any refutation. On the additive parameter space $\mathcal D$ write $e_\xi(U)=\omega^{\langle\xi,U\rangle}$. The characters multiply by adding indices. A nontrivial character sums to zero by translation, while $|\mathcal D|$ is invertible. Orthogonality and the count of characters give a basis of the function space. A function depending only on linear observations has support in the annihilator of their common kernel, by translation invariance under that kernel.

The images of derived lines must stay in a space $I_a$ excluding $1$. Multiplication may increase the radius. An intersection identity will bring it back after cancellation. For $48(2r)<d$ and $a\le r$ put
\begin{align*}
 V_a&=\langle e_\xi:|\xi|\le a\rangle,\\
 I_a&=\langle e_\xi-\omega^{\theta(\xi-\eta)}e_\eta:
 |\xi|,|\eta|\le a,\ \xi-\eta\in L\rangle .
\end{align*}
All differences lie within radius $2r$, where \eqref{eq:theta} respects legal sums.
\begin{lemma}\label{lem:fourier}
For $a\le b\le r$ we have $1\notin I_b$, $I_b\cap V_a=I_a$, and $V_{b-a}I_a\subseteq I_b$. Over $\mathbb C$ the functional
\[
 \mathcal L(e_\xi)=
 \begin{cases}\omega^{\theta(\xi)}&\xi\in L,\\0&\xi\notin L\end{cases}
 \quad (|\xi|\le r)
\]
annihilates $I_r$, sends $1$ to $1$ and satisfies $\mathcal L(\bar f f)\ge0$ for $f\in V_{\lfloor r/2\rfloor}$.
\end{lemma}
\begin{proof}
In each $L$-coset meeting the ball of radius $b$, choose one index $\xi_0$ in the ball. Map $e_\xi$ to the basis symbol of its coset times $\omega^{\theta(\xi-\xi_0)}$. Additivity on the three differences kills every generator of $I_b$. Conversely each character reduces modulo $I_b$ to that multiple of its representative. Hence the kernel is exactly $I_b$ and no single character is in it. Changing representatives only rescales each symbol by a nonzero factor. Choosing representatives in the smaller ball whenever possible proves the intersection formula. Multiplying by a character translates both indices, preserving their difference and increasing their costs by at most the translating cost. This proves the product inclusion.

Taking the zero coset coordinate with representative zero gives $\mathcal L$. Negating frequencies conjugates the phases. The matrix $\mathcal L(\bar e_\xi e_\eta)$ on the half ball vanishes between cosets. Inside one coset it equals $\bar u_\xi u_\eta$ for $u_\xi=\omega^{\theta(\xi-\xi_0)}$, by the same three differences. Each block is positive semidefinite.
\end{proof}

\paragraph*{Vanishing on a coset.}
Suppose $K\le L$ and $\langle\zeta,U_*\rangle=\theta(\zeta)$ on $K$ through radius $2r$. A sum in $V_a$ vanishing on $U_*+K^\perp$ belongs to $I_a$. Indeed distinct $K$-cosets give distinct characters on $K^\perp$, hence independent ones. Within each coset the coefficients weighted by $\omega^{\langle\xi,U_*\rangle}$ thus sum to zero. The weight ratio for $\xi,\eta$ there is $\omega^{\theta(\xi-\eta)}$, so reduction to one representative gives zero modulo $I_a$.

\begin{proposition}\label{prop:degree}
For the groups of Section~\ref{sec:groups} satisfying \eqref{eq:comparison}, PC in characteristic different from $p$ and real SOS both require degree greater than
$D=\lfloor d/(128 B_0)\rfloor-1$ for sufficiently large $d$.
\end{proposition}
\begin{proof}
Evaluate the bits as indicators of $(x,c)\mapsto(T(U)x,c)$, obtaining an algebra homomorphism $\Phi$ into functions of $U$. By \eqref{eq:cost} each bit uses frequencies of cost at most $B_0$. Thus degree $j$ maps into $V_{jB_0}$ by subadditivity. Take $r=(D+1)B_0$. The factor $128$ leaves $96r<d$ even after one multiplication, and we take $D\ge3$.

Boolean, sum and conflict equations hold pointwise. For a forbidden assignment of degree $j\le D$, take its source tuple $\mathbf x$. Frequencies lie in $D_{\mathbf x}$ and cost at most $jB_0$. For compatible $U_*$ every point of $U_*+H_{\mathbf x}^\perp$ is compatible by \eqref{eq:adapted} and preserves the marking. Hence the assignment vanishes there and its image belongs to $I_{jB_0}$ by the coset argument.

Inductively every PC line has image in $I_{DB_0}$. Linear combinations preserve this. Multiplication first gives membership in $I_r$, but the resulting line has image in $V_{DB_0}$ even if multilinearization lowered its degree. Lemma~\ref{lem:fourier} returns it to $I_{DB_0}$, excluding $1$. For SOS work over $\mathbb C$. Every axiom multiple maps into $I_{DB_0}$ by the product inclusion. Each real square maps to $\overline{\Phi(f_i)}\Phi(f_i)$ with $\Phi(f_i)$ of cost at most $\lfloor D/2\rfloor B_0$. Applying $\mathcal L$ gives $-1\ge0$.
\end{proof}

\subsection{Eighteen matrices and a uniform homogeneous restriction}\label{sec:blocks}
Degree alone cannot distinguish repeated observations from independent ones. We keep a small copy of the trace obstruction free inside a much larger random matrix. Every parameter must remain individually uniform after conditioning on the homogeneous commutator equation, so we arrange that deleting any one matrix leaves a scalar common centralizer.

\medskip
\noindent\begin{minipage}{\linewidth}
\captionsetup{type=table}\caption{The three parts of the matrix tuple. The full-size matrices and the shifts give two disjoint sets with scalar common centralizer.}\label{tab:blocks}
\centering\small
\begin{tabular*}{\linewidth}{@{\extracolsep{\fill}}lll@{}}
\toprule
Indices & Matrices on $k^e\oplus k^{d-e}$ & Purpose\\
\midrule
$1,\ldots,8$ & $\left(\begin{smallmatrix}A_i^0&0\\0&0\end{smallmatrix}\right)$ & Preserve the local obstruction\\
$9,\ldots,16$ & Full $d\times d$ tuple satisfying \eqref{eq:comparison} & Control rank on the whole space\\
$17,18$ & Jordan shift $J$ and $J^\top$ & Span all trace-zero outputs\\
\bottomrule
\end{tabular*}
\end{minipage}\par\medskip
Choose both eight-tuples in Table~\ref{tab:blocks} by Lemma~\ref{lem:comparison}, the first in dimension $e$ and the second in dimension $d$. The middle tuple also protects the restriction if a shift is deleted. Otherwise the shifts alone generate the matrix units, since for the upper shift $I-J^\top J=E_{11}$ and its left and right translates by powers of $J^\top,J$ give all $E_{ij}$. Thus the $18=8+8+2$ matrices have the deletion property and satisfy \eqref{eq:comparison} globally. Use $a_0=11\cdot18+3=201$ in Section~\ref{sec:groups}. Set
\[
 d=8192e,\qquad s=\lfloor e/256\rfloor.
\]
Thus $48(4s)<e$ for local addition, and $de/512=16e^2$ gives a probability exponent twice the number of free entries.

Write $\partial_0,\Delta_0,L_0,\theta_0$ for the corner operators and data. Let $\iota Z$ insert eight free $e\times e$ matrices in the first eight upper left corners, with zeros elsewhere. Use the common restriction
\begin{equation}\label{eq:restrict}
 U=U^0+\iota Z,\qquad U^0\text{ uniform in }\ker\partial,\qquad
 \partial U-E=\diag(\partial_0 Z-E_{11}^{(e)},0).
\end{equation}
The last equality follows by block multiplication, with $E=E_{11}^{(d)}$. Each individual component of $U^0$ is uniform in $M_d(k)$. Indeed the remaining commutators span the trace-zero space by the deletion property and trace duality. They can cancel any prescribed component's contribution. Thus the projection of the kernel is surjective with equal fibers. We need no independence between components.

\subsection{Moving the error to one pairing}\label{sec:error}
Why change the bijection of Section~\ref{sec:groups}? Under \eqref{eq:restrict} its observation $\ell_x\partial U$ equals $\ell_x\partial(\iota Z)$ for \emph{every} offset $U^0$. Randomizing $U^0$ does nothing to this test. We move the multiplication error to one pairing so that each remaining test reads a row or column of a single matrix. For such a test the individual uniformity proved above suffices.

On $\mathcal X$ now fix $z$ and use
\[
 g_U(x,p',q)=(x,p',q-R_U(p'-p_0(x))-\sigma Ex).
\]
This shear sends $v_1(x)$ to $v_0(x)$. It preserves each numbered space except possibly $U_c=X_0\oplus\ker\pi$. Indeed its action on $P\oplus Q$ has the paired shears of \eqref{eq:normal}, and only $U_c$ among the proper spaces tests the $Q$-component contributed by $X_0$. Use $g_{U,i}=g_U|_{U_i}$ for $i\ne c$, but on $U_c$ use
\[
 g_{U,c}(x,0,q)=(x,0,q+R_U p_0(x)-\sigma\partial U x).
\]
This is an invertible shear within $U_c$ by $\pi R_U p_0=\partial U$ and $\pi\sigma=I$. Extend $g_U$ by $g_{U,i}^{-\top}$ on $F_i$ and identity on $H_i$. Transpose on the input space and leave the center fixed to obtain a bijection $f_U:G_0\to G_1$ of sets.

The label forms and all $C_i$ except $C_c$ pull back exactly. In the cross term of $C_c$ the inclusion of $U_c$ into $\mathcal X$ becomes $g_U|_{U_c}\,g_{U,c}^{-1}$, because the second tensor factor acts by the inverse transpose. Subtracting the inclusion gives
\[
 (x,0,q)\longmapsto \sigma(\partial U-E)x.
\]
For an element $a$ write $z_a$ for the $X_0$-coordinate of its $F_c^*\simeq U_c$ part. On inputs $a,b$ the error is
$a_X(\sigma(\partial U-E)z_b)-b_X(\sigma(\partial U-E)z_a)$
by the order of the wedge factors. Consequently the map preserves multiplication on the span of the inputs together with the whole center whenever
\begin{equation}\label{eq:column}
                   (\partial U-E)z_a=0\quad\text{for every input }a .
\end{equation}
Here and below such a span uses the input coordinates in $V$. With the center adjoined it is a subgroup by the product formula. The bijection restricts to an isomorphism onto its image there.

\begin{lemma}\label{lem:cost}
Apart from constant checks, $f_U(a)=b$ is a conjunction of specifications
\begin{equation}\label{eq:read}
              \lambda U_i'=\lambda'\quad\text{or}\quad U_i'x=y ,
\end{equation}
including a specification of $U_1'z_a$. There are at most $B_{\rm obs}=2+2a_0$ per parameter, two from the common block and two per private block.
\end{lemma}
\begin{proof}
Write the $X_0,P,Q$ rows of $a_X$ as $r,\lambda,\mu$. On the common block the transpose gives
\[
 (r,\lambda,\mu)\longmapsto
 (r+(\mu R_U)p_0-\mu\sigma E,\ \lambda-\mu R_U,\ \mu).
\]
Thus comparing the $P$ rows determines $\mu R_U$ and leaves only a constant check on $X_0$. Its blocks $2i-1,2i$ specify two rows of $U_i'$.

On $F_j^*\simeq U_j$ for $j\ne c$, compare the inverse shear in ambient coordinates. It fixes $x,p'$ and adds $R_U(p'-p_0(x))+\sigma Ex$ to $q$. Thus each of the two blocks for $i$ specifies one column in a known direction, even on graph subspaces.

On $F_c^*$ the change is $-R_U p_0(z_a)+\sigma\partial U z_a$. Both old and new $q$ lie in $\ker\pi$, where
\[
 q_2=A_1q_1+\sum_{i=2}^t(A_iq_{2i-1}-q_{2i}).
\]
Omitting block two is therefore lossless and removes the entire $\sigma$ term. Block $2i-1$ specifies $U_i'z_a$ and block $2i$ for $i>1$ specifies $U_i'A_i z_a$. In particular the first test retains the direction $z_a$. The $H_j$ and center tests are constant.
\end{proof}

\subsection{From observations to monomial size}\label{sec:monomials}
A power of a bit imposes exactly the same conditions as the bit itself. For a monomial $M$ collect all its specifications \eqref{eq:read}, retaining even redundant ones. Let $R_i(M)$ span the prescribed row directions $\lambda$, and $S_i(M)$ the column directions $x$ for parameter $i$. Define
\[
 \rho(M)=\max_i\big(\dim R_i(M)+\dim S_i(M)\big).
\]
A failed constant check gives the zero function. We give the argument with a bound $b$ on the number of specifications per parameter per bit, initially $b=B_{\rm obs}$. Take $e$ sufficiently large that $4B_{\rm obs}\le s$ to allow for the two later encodings.

\begin{lemma}\label{lem:kill}
For any collection of fewer than $p^{8e^2}$ distinct monomials there is a single $U^0$ in \eqref{eq:restrict} making every member with $\rho(M)>s$ identically zero for all $Z$.
\end{lemma}
\begin{proof}
Fix one $M$ of cost above $s$. In some component the two dimensions sum to more than $\lfloor e/256\rfloor$, so one exceeds $e/512$. Fix $Z$ as well. This component is a translated uniform matrix. Extending the independent directions to a basis shows that prescribing $j$ such outputs costs a factor $p^{-dj}$. The survival probability is thus at most $p^{-de/512}=p^{-16e^2}$. Taking a union over all $p^{8e^2}$ corners bounds the probability of any survival of this monomial by $p^{-8e^2}$. A second union over the collection gives probability strictly below one.
\end{proof}

Let $\Phi_0$ evaluate bits as functions of $Z$. Use Lemma~\ref{lem:fourier} on the corner with $r=2s$, denoting its objects by $V_a^0,I_a^0,\mathcal L_0$. Products can reach radius $2s$ and frequency differences $4s$. Lemma~\ref{lem:kappa} suffices here. Theorem~\ref{thm:persistence} would require a smaller initial radius, at most $4s/32$.

\begin{lemma}\label{lem:cheap}
If $\rho(M)\le s$ then $\Phi_0(M)\in V_{\rho(M)}^0$. For a forbidden assignment of this cost, $\Phi_0(M)\in I_s^0$.
\end{lemma}
\begin{proof}
All frequencies are linear combinations of scalar observations. Before compression, the trace coefficient of $\lambda U_i'x$ is $x\lambda$. Thus the sum for each parameter is a matrix with row space in $R_i(M)$ plus one with column space in $S_i(M)$. Upper left compression cannot increase rank and the offset contributes only constants. This proves the support bound.

The first column test in Lemma~\ref{lem:cost} puts all $z_a$ in $S_1(M)$. Let $H\le k^e$ span their projections to the first $e$ coordinates. Then $\dim H\le s$ and \eqref{eq:column} follows from
\begin{equation}\label{eq:corner}
                    \partial_0 Z|_H=E_{11}^{(e)}|_H .
\end{equation}
Choose a nonzero row $\mu$ annihilating $H$ and a column $w$ with $\mu w=1$. The matrix $E_{11}^{(e)}-w\mu$ has trace zero, hence a preimage under $\partial_0$, proving consistency. Testing \eqref{eq:corner} against all rows and vectors of $H$ yields coefficient space
\[
 K_H=\{\Delta_0 T:\im T\subseteq H\}\le L_0 ,
\]
since such $T$ are sums of products of columns in $H$ with rows. Each such $T$ has rank at most $s$ and $|\Delta_0 T|\le 2s$. In fact $T=\kappa_0(\Delta_0 T)$ because their scalar difference has rank at most $s+32s<e$. Thus the right sides are exactly $\theta_0(\Delta_0 T)$. On the entire solution coset of $K_H^\perp$, the marking is impossible by \eqref{eq:column}, even for an arbitrarily long tuple. The coset argument after Lemma~\ref{lem:fourier} proves the assertion.
\end{proof}

\begin{theorem}\label{thm:size}
The class-two pairs with the eighteen matrices require at least $p^{8e^2}=N^{\Omega_p(\log N)}$ distinct monomials for PC over every field of characteristic different from $p$, and for explicit real SOS.
\end{theorem}
\begin{proof}
Suppose there are fewer. Apply Lemma~\ref{lem:kill} to the whole proof. Every PC line maps into $V_s^0$ by Lemma~\ref{lem:cheap}. Initial lines map into $I_s^0$, since Boolean, sum and conflict axioms hold pointwise and costly forbidden monomials vanish. Induct on the lines. Linear combination preserves $I_s^0$. Each bit has image in $V_b^0$, so multiplication takes the previous image into $I_{s+b}^0$. As the new line itself maps into $V_s^0$ and $s+b\le2s$, the intersection identity returns its image to $I_s^0$. This handles cancellation and Boolean reduction at any degree. The last line cannot be $1$.

For SOS the collection comprises bases, multipliers and used axioms. The first two map into $V_s^0$, the last into $I_s^0$. Hence every axiom multiple maps into $I_{2s}^0$ and every square has nonnegative $\mathcal L_0$-value. The identity would give $-1\ge0$. Finally $\log N=\Theta_p(e)$ by the dimension count.
\end{proof}

\subsection{Synchronizing two primes with a cyclic quotient}\label{sec:solv}

If the factors could be handled separately, the characteristic of an easy factor could help refute the whole instance. We put both members of each pair into both groups. The image of one quotient generator will determine which pair must be interchanged.

\begin{theorem}\label{thm:solv}
There are infinitely many pairs of nonisomorphic solvable groups of order $M$ requiring $M^{\Omega(\log M)}$ monomials in ordinary PC over every field and in explicit real SOS, even with marked-subgroup exclusions. Counting group WL Version II requires $\Omega(\log M)$ positions.
\end{theorem}
\begin{proof}
Take $p_1=7,p_2=13$, distinct odd primes congruent to one modulo three, so each multiplicative group contains a scalar $\lambda_h$ of order three. Construct $G_{h,0},G_{h,1}$ at the same $e$ over $k=\F_{p_h}$ as in Section~\ref{sec:blocks}. Write
\[
 B_h=G_{h,0}\times G_{h,1},\qquad B=B_1\times B_2,\qquad
 \rho_{h,b}(x,c)=(\lambda_h^b x,\lambda_h^{2b}c)\quad(b=\pm1).
\]
Bilinearity makes each $\rho_{h,b}$ an automorphism. Form two groups $B\rtimes\langle t\rangle$ with $|t|=3$. On factor $(h,i)$ let conjugation by $t$ act with exponent $b=(-1)^i$ in the source and $b=\varepsilon_h(-1)^i$ in the target, where $(\varepsilon_1,\varepsilon_2)=(1,-1)$. We have $\log M=\Theta(e)$. The derived subgroup lies in $B$, which has derived length at most two.

\paragraph*{Why the quotient forces a swap.}
Each $B_h$ is the unique Sylow $p_h$-subgroup. An isomorphism would act on the common quotient by one exponent $\nu=\pm1$. Changing a lift introduces only inner conjugation on $B_h$, trivial on its center and central quotient. The two eigenvalues on the quotient by the center are distinct, forcing factor $i$ there to go to the summand $i'$ with
\[
                       (-1)^i=\nu\varepsilon_h(-1)^{i'}.
\]
Commutators span each corresponding center, forcing the same matching there. In the unique layer with $\nu\varepsilon_h=-1$, the alternating maps of the two factors would therefore be equivalent. Such an equivalence gives a group isomorphism by the product formula, contradicting Proposition~\ref{prop:noniso}.

\paragraph*{Choosing a layer for the lower bound.}
Fix a proof field and choose $h$ with $\operatorname{char} F\ne p_h$, using either layer over $\R$. Choose $\nu$ so the other layer stays in place. For elements written $bt^j$, send $j$ to $\nu j$, leave the other layer fixed and act on layer $h$ by
\begin{equation}\label{eq:swap}
             (u_0,u_1)\longmapsto(f_U^{-1}(u_1),f_U(u_0)).
\end{equation}
It intertwines the actions because $f_U$ is linear separately on input and center. An assignment to $(w_0,w_1)$ tests $f_U(u_0)=w_1$ and $f_U(w_0)=u_1$, giving $b=2B_{\rm obs}$ by Lemma~\ref{lem:cost}. In computing $\rho$ use both tests. For cost at most $s$, the vectors $z_{u_0},z_{w_0}$ together span at most $s$ dimensions. Use all of them in \eqref{eq:corner}.

On any solution realizing the assignments, let $K_1$ and $K_2$ be the subgroups spanned by the $u_0$ inputs and the $w_0$ inputs, respectively, each with full center. By \eqref{eq:column}, $f_U$ is an isomorphism on each onto its image. Thus \eqref{eq:swap} is an isomorphism from $K_1\times f_U(K_2)$ onto $K_2\times f_U(K_1)$. All these subgroups are stable under the scalar actions. Including the other layer and adjoining $t$ therefore gives an isomorphism on a subgroup containing the source assignments. Indeed the map respects products $bt^j b't^{j'}$ there because it respects the base product and intertwines conjugation by $t$ with conjugation by $t^\nu$. This rules out any forbidden marking.

Hence Lemma~\ref{lem:cheap} applies, and Lemma~\ref{lem:kill} and the induction in Theorem~\ref{thm:size} give at least $p_h^{8e^2}\ge7^{8e^2}$ monomials. The inputs were fixed before the field. No division by three occurs.

\paragraph*{One bijection for the two factors.}
For counting WL, fix either choice of $h$ and its corresponding $\nu$.
In \eqref{eq:swap} use the map $T(U)$ of Section~\ref{sec:groups} with the center fixed.
Before exchanging the two factors, the action on their input coordinates is
\[
              (x_0,x_1)\longmapsto(T(U)x_0,T(-U)x_1).
\]
For a tuple of $m$ elements, impose \eqref{eq:adapted} on the list of all $2m$ input coordinates in this layer. To check the inverse map on $x_1$, the relevant forward input is $T(-U)x_1$. Its observation equals $O_{x_1}$ by orbit invariance. Thus the two forward lists satisfy \eqref{eq:local}. The subgroup argument above gives a marked isomorphism.

Suppose $2(m+1)\le k_*$. Partition the underlying set into orbits of the displayed action, fixing the remaining coordinates. For one representative of each orbit append its two inputs together to the old list. The correction in Lemma~\ref{lem:orbit} supplies one parameter for this enlarged list and preserves both images at every old position. The two new observations are constant throughout the orbit, so that parameter works on the whole orbit and permutes it. Combining these orbit permutations and then applying the fixed swap and quotient map gives one bijection before the new point is chosen. Deletion of a position drops both of its inputs. The round induction in Theorem~\ref{thm:wl} now applies, and $k_*=\Theta(\log M)$.
\end{proof}

For nonisomorphic groups of order $m$, choose at most $q=\lceil\log_2 m\rceil$ generators and guess their images. Three rows force each successive product. Each guess leads to a collision or a failed product, so PC excludes it in degree at most $q+3$.

For SOS, conditioning a degree-$2(q+3)$ pseudoexpectation on a positive-weight guess leaves degree six for the same propagation by Cauchy--Schwarz. Proposition~\ref{prop:upper} in Appendix~\ref{app:enumeration} proves the matching $m^{O(\log m)}$ size bounds.

\subsection{Uncolored connected simple graphs}\label{sec:graph}

We need a graph in which one vertex assignment reads at most two group assignments. This leads to a different encoding from the Latin square graphs of Corollary~\ref{cor:latin}.

Give each element $a$ a vertex $v_a$. For each ordered pair $(a,b)$ connect a new vertex $u_{a,b}$ to three ports $p_{a,b,1},p_{a,b,2},p_{a,b,3}$, joined respectively to $v_a,v_b,v_{ab}$. Give port $i$ another $i+1$ private leaves. The resulting degrees $4,5,6$ distinguish the roles from each other and from the pair vertex of degree three. For $M>2$ this gives a connected simple graph on $n=M+13M^2$ vertices from which the table is recoverable up to isomorphism (Appendix~\ref{app:ports}).

\begin{theorem}\label{thm:graph}
The graphs of the two groups of Theorem~\ref{thm:solv} are nonisomorphic. Their ordinary vertex permutation axioms require $n^{\Omega(\log n)}$ monomials in PC over every field and in explicit real SOS.
\end{theorem}
\begin{proof}
Table recovery and Theorem~\ref{thm:solv} give nonisomorphism. Fix the layer and orientation as in that theorem. For the resulting group bijection $f$, lift each element by $v_a\mapsto v_{f(a)}$ and each pair by $u_{a,b}\mapsto u_{f(a),f(b)}$. Lift ports and leaves by the same change of indices, retaining the role and the local leaf number. This is a vertex bijection for every parameter value.

A pair, port or leaf assignment reads $f(a)=a'$ and $f(b)=b'$ plus constant checks. An element assignment reads just one group image. Each group image uses two forward tests in \eqref{eq:swap}, so the specification bound is $b=4B_{\rm obs}\le s$. Include the column directions from both tests when computing $\rho$.

The first two ports follow the indices $a,b$ by construction. Only the third port tests whether the bijection preserves their product. For a forbidden pair of cost at most $s$, impose \eqref{eq:corner} on the expanded tests. On any solution realizing the assignments, the subgroup from Theorem~\ref{thm:solv} contains both indices $a,b$ of the third port. Consequently
\[
 c=ab\quad\Longleftrightarrow\quad f(c)=f(ab)
       \quad\Longleftrightarrow\quad f(c)=f(a)f(b).
\]
The first equivalence uses injectivity and the second uses multiplication on that subgroup. This excludes both edge and nonedge errors on the solution coset. Lemma~\ref{lem:cheap} now supplies the axiom step, and the restriction and induction in Theorem~\ref{thm:size} apply with the stated $b$. Finally $\log n=\Theta(e)$.
\end{proof}

\subsection{Holding the inference rules fixed}\label{sec:sparse}

To compare representations, allow the following dynamic rules on the original bits over a fixed field. Start with the permutation axioms. Take linear combinations, multiply a line by an explicitly supplied function, or replace a line by any function equal to it on the entire Boolean cube. A refutation ends with $1$. Use one representation for all lines and multipliers. In the sparse version these are lists of ordinary monomials in the bits with coefficients. Charge distinct monomials across the lines, used axioms and multipliers. For a product the verifier forms all pairs of listed terms and collects coefficients after Boolean multilinearization. The squarefree monomials form a basis on the cube, so this checks equality in polynomial time over fixed prime fields.

\begin{corollary}\label{cor:sparse}
The PC monomial lower bounds of Theorems~\ref{thm:size}, \ref{thm:solv} and~\ref{thm:graph} hold under these rules for sparse polynomials, with the same restrictions on the field.
\end{corollary}
\begin{proof}
Apply Lemma~\ref{lem:kill} once to all charged monomials of a putative smaller proof. Every line and multiplier has image in $V_s^0$ and every axiom in $I_s^0$. Evaluation uses Boolean points, so any allowed replacement has exactly the same image. Linear combinations preserve $I_s^0$. For a proved line $P$ and a multiplier $A$, the new line has image
\[
 \Phi_0(AP)\in (V_s^0 I_s^0)\cap V_s^0
             \subseteq I_{2s}^0\cap V_s^0=I_s^0 .
\]
Here the intersection uses the representation of the output line. Even if the product is simplified immediately, no expanded product need be charged. Thus $1$ remains impossible.
\end{proof}

Ordinary PC uses only variable multipliers, so its upper bounds carry over. Each listed monomial needs at least one bit. Thus the lower bound also applies to bit length, the measure used for the programs below. The SOS result remains a separate bound on explicit identities.

\section{Constant-width Boolean ROABP refutations in any prescribed order}\label{sec:cert}

\begin{theorem}\label{thm:upper}
On the class-two pairs, ordinary PC in characteristic $p$ has constant-degree, polynomial-size refutations. On all three families, over $\mathbb Q$ or any fixed $\F_q$ with $q$ prime, in every prescribed common variable order, dynamic Boolean ROABP refutations have polynomial bit length and width $O(p^3)$, taking $p=13$ as the larger modulus for the two-prime constructions. Only the ordinary table or graph axioms are needed.
\end{theorem}

\subsection{Proof rules and guarded assignments}

Use the rules of Section~\ref{sec:sparse}. A Boolean ROABP multiplies a start row, one transition matrix per bit selected by its value, and a final column. Width is the largest intermediate dimension. All lines and explicit multipliers share the prescribed order and width bound. Each line asserts that its function is zero. Direct sums add programs and tensor products multiply them. Monomials have width one and affine forms width two.

For polynomial-time verification, propagate the span of the difference program's start row through both transitions at each layer. This gives the span of all reachable rows by induction. Equality holds exactly when the final column annihilates this span. Appendix~\ref{app:bits} accounts for bit costs, including over $\mathbb Q$.

In either system a guard $G$ is a product of a bounded number of assignment bits, possibly $1$. Under $G$ we write $P=0$ as $GP=0$. To exclude a partial assignment $M$, derive $GMX_{a,b}=0$ for each partner $b$ and sum by the row axiom. Use columns for preimages. To test a word, expand the partners of its intermediate products. Eliminate the innermost choice first, keeping each partial sum a monomial times an affine form of width two. Bounded words thus cost constant degree in PC and constant width in Boolean ROABP (Appendix~\ref{app:words}).

\subsection{One additive map for all rows}

The image of $a$ must pass two tests. It must be allowed in its own row, and its projection must extend to an additive assignment on all rows at once.

Suppose that under $G$ we have established two-way correspondence of subgroups $H,H'$ and excluded all images of each $a\in H$ outside $A_a\subseteq H'$.

Subtract the terms outside $H'$ from guarded rows and outside $H$ from guarded columns to obtain the subgroup sums. The other subgroup axioms are parent axioms times $G$. Check a homomorphism $\pi'\colon H'\to L=k^\ell$ on the target table, with $k=\F_p$. Put
\[
 L_a=\langle\pi'(b):b\in A_a\rangle,\qquad
 \mathcal T=\{(t_a)_{a\in H}:t_a\in L_a,\ t_{ac}=t_a+t_c\text{ for all }a,c\in H\}.
\]
An admissible $f$ gives $t_a=\pi'(f(a))$. Additivity kills commutators and $p$th powers, so each solution factors through $H/([H,H]H^p)$. Write $\mathcal T[a]$ for the projection at $a$.

\begin{lemma}\label{lem:extension}
If $a\in H$, $b\in H'$ and $\pi'(b)\notin\mathcal T[a]$, then $GX_{a,b}=0$ has derivations of constant degree in characteristic-$p$ PC and width $O(p^3)$ in Boolean ROABP, given the guarded exclusions. Both have polynomial additional size for fixed $p$ and polynomially bounded $\ell$.
\end{lemma}
\begin{proof}
Choose $\lambda_0$ annihilating $\mathcal T[a]$ but nonzero on $\pi'(b)$. The annihilator of a kernel is the row space, so elimination expresses $\lambda_0(t_a)$ as a linear combination over $k$ of
\[
 \lambda(t_u)\quad(\lambda\in L_u^\perp),\qquad
 \lambda(t_{uv}-t_u-t_v)\quad(\lambda\in L^*).
\]
Taking bases gives polynomially many rows. Gaussian elimination finds all the coefficients in polynomial time. Substitute $\widetilde t_u=\sum_{w\in H'}\pi'(w)X_{u,w}$ throughout.

In PC the first rows are linear combinations of exclusions since the coefficients vanish on $A_u$. For an additive row, multiply each term by the missing row sums to enumerate assignments on at most three distinct source elements. Each difference follows by multiplying a row equation by a monomial. Wrong products vanish by table axioms, reducing repeated bits by Booleanity. Correct products have coefficient zero by additivity of $\pi'$. The degree is at most $\deg G+3$. Combine the rows and multiply by $X_{a,b}$. Row conflicts and Booleanity leave $GX_{a,b}\lambda_0(\pi'(b))=0$ with invertible coefficient.

In Boolean ROABP represent a substituted scalar row $\Lambda$ by $A_\Lambda=1[\Lambda=0\bmod p]$. A width-$p$ automaton starts at the constant term, adds each bit's contribution to the residue in $k$ and accepts zero. Each input has one path, so the zero-one transitions work over any proof field. We derive $G(1-A_\Lambda)=0$. For an initial row, expand assignments to the same set of at most three source elements. An exclusion or a wrong product closes a branch. Otherwise the assignment monomial $M$ fixes the residue to zero.

For each prescribed bit $X_i=c_i$, Booleanity or a row conflict gives $GM(X_i-c_i)=0$. For the current test $A$ we have on the entire cube
\[
 A-A|_{X_i=c_i}=(X_i-c_i)(A|_{X_i=1}-A|_{X_i=0}).
\]
Fixing a bit uses the chosen transition for both values, preserving order and width. Multiply the zero line by the parenthesized difference and telescope. Each partial sum needs only the initial and current tests. The last test is one, giving $GM(1-A_\Lambda)=0$. Sum out $M$ with the common factor $1-A_\Lambda$ (Appendix~\ref{app:substitute}).

Given two proved rows, use $1-AB=(1-A)+A(1-B)$ with $A=A_\Lambda$, $B=A_\Gamma$. Multiply the guarded conclusion by $1-A_{\Lambda+\Gamma}$. On the entire cube,
\[
 A_\Lambda A_\Gamma(1-A_{\Lambda+\Gamma})=0
\]
because two zero residues sum to zero. Thus the product equals $G(1-A_{\Lambda+\Gamma})$ everywhere. Nonzero scalar multiples preserve the test and zero multiples give the constant one. Each addition therefore uses at most three tests at once and returns to one. This gives width $O(p^3)$ and polynomially many steps.

For the final row $\Lambda=\lambda_0(\widetilde t_a)$ multiply the conclusion by $X_{a,b}$. Under this assignment the residue is nonzero, so the same substitution derives $GX_{a,b}A_\Lambda=0$. Adding yields the exclusion.
\end{proof}

\subsection{Excluding an entire row}

\begin{proof}[Proof of Theorem~\ref{thm:upper}]
Consider $\widehat G_0\to\widehat G_1$, allowing an extra elementary abelian central $p$-factor on each side. No input color names the subgroups in \eqref{eq:directions}. The identity is the only solution of $x^2=x$. A noncommuting witness rules out a central element paired with a noncentral one. Lemma~\ref{lem:certified} then identifies each distinguished central line by rank.

Suppose a proposed match $c\mapsto c'$ of central generators has $r(c)>r(c')$. Choose $w_1,\ldots,w_{r(c)}\in J_c$ with nonsingular matrix $(d_{ij})$ given by $[w_i,w_j]=c^{d_{ij}}$. Expand their partners $w_i'$. If $w_i'\notin J_{c'}$, take $v'$ with $[w_i',v']\notin\langle c'\rangle$. Each proposed preimage $v$ satisfies $[w_i,v]=c^b$ for some $b$, and the proposed images violate that equality. If all $w_i'$ lie in $J_{c'}$, their commutator matrix in units of $c'$ has rank at most $r(c')$. Hence $[w_i',w_j']\ne(c')^{d_{ij}}$ for some $i,j$. In both cases the fixed tables tell us which word test closes the branch.

Each positive rank identifies a unique line by \eqref{eq:private}. For a $J_i$ mismatch, expand the image of $c_i$ and test a commutator outside the line. A noncommuting witness in $J_i$ tests its centralizer. To test a product of two certified subgroups, decompose a member and expand both images. This gives $D_i$ and, by successive products of central lines, $Z_0$. A commutator outside $Z_0$ witnesses nonmembership in $D_{\rm lab}$. Columns give the reverse exclusions.

The Gram test may expand $2a_0=402$ witnesses at once, costing $m^{402+O(1)}$ operations on a table of order $m$. Appendix~\ref{app:diff} gives an alternative for both systems. After the membership tests, its finite-difference argument keeps one temporary image and expands at most two further rows at a time.

Let $A_a$ enforce these memberships and take $\pi'(b)=b_X$, additive by the product formula. A full-space index forces $t_a=0$ whenever $a_X=0$. Thus every $t\in\mathcal T$ factors as $t_a=T a_X$ for a linear map over $k$. Since $D_i$ projects onto $U_i^\perp$ and this condition survives taking spans, \eqref{eq:directions} gives
\[
 T(U_i^\perp)\subseteq U_i^\perp,\qquad T(S_0^\perp)\subseteq S_1^\perp.
\]
Hence $g=T^\top$ preserves all $U_i$ and sends $S_1$ into $S_0$. In this direction \eqref{eq:transport} gives $\partial U=-\delta E$, forcing $\delta=0$ even for singular $g$. By \eqref{eq:normal}, $g$ kills $Q$.

Choose $a$ with $a_X|_{Q_1}\ne0$. The two tests on this row give incompatible requirements.
\[
 t_a|_{Q_1}=0\quad(t\in\mathcal T),\qquad b_X|_{Q_1}\ne0\quad(b\in A_a).
\]
The first follows from $g|_Q=0$, the second from the \emph{reverse} membership exclusion for $U_i=Q_1$. Thus no candidate projection lies in $\mathcal T[a]$. Lemma~\ref{lem:extension} excludes the entire row. Summing eliminates $G$, proving both claims for the class-two pairs with $G=1$.

\paragraph*{Both primes.}
Guard by $X_{t,y}$ in Section~\ref{sec:solv}. The tests $t^3=1$ and $t\ne1$ leave only images of order three, with quotient exponent $\nu=\pm1$ since $3\nmid |B|$. Choose $h$ with $\nu\varepsilon_h=-1$. Put $p=p_h$ and represent $\lambda_h$ by an integer $\lambda$ between $1$ and $p-1$. Use
\[
 B_h=\{a:a^p=1\},\qquad
 H(t)=\{a\in B_h:tat^{-1}a^{-\lambda}\in Z(B_h)\},
\]
replacing $t$ by $y$ in the target. The quotient and other layer have orders prime to $p$. Modulo the center the second test selects the $\lambda_h$-eigenspace since inner conjugation acts trivially there. Distinct eigenvalues give $G_{h,0}\times Z(G_{h,1})$ in the source and $Z(G_{h,0})\times G_{h,1}$ in the target. Bounded words and a noncommuting witness in $B_h$ certify both tests in either direction. The preceding argument eliminates $X_{t,y}$ in the same proof field for either $h$. Sum over $y$.

\paragraph*{Graph axioms.}
Element vertices have degree $3M$. Every other degree is at most six. For unequal degrees, write $d_0$ for the smaller one. Expand the partners of $d_0+1\le7$ distinct neighbors on the larger side. Every branch violates adjacency or injectivity. Subtracting these exclusions gives the element row and column sums. For $a,b,ab\mapsto a',b',c'$ with $a'b'\ne c'$, expand $u_{a,b}$ and its three ports. The first two roles force the image $u_{a',b'}$ and the third forces $c'=a'b'$. Columns give the reverse exclusions (Appendix~\ref{app:portproof}). Apply the table proof with identity transitions on all other bits to preserve the given order.
\end{proof}

\section{Scope and open questions}\label{sec:limits}
The two-prime construction fixes the groups before the proof field. In the lower bound the field determines the layer. In the short proof the proposed image of the quotient generator determines the layer, with field and order fixed. Corollary~\ref{cor:sparse} compares dynamic representations. The SOS bound concerns explicit identities. We draw no conclusions about static ROABP-IPS, general circuits or the complexity of deciding group isomorphism.

Can one find the eight matrices deterministically in polynomial time? Can class-two groups alone force large PC proofs in every characteristic? On which other group tables does additive extension exclude an entire row?

\paragraph*{Lean formalization.} The Lean~4 proofs are available at \url{https://github.com/Minkow/CountingGroupWL}. They cover the main results and both rank tests. Appendix~\ref{app:lean} gives the entry points and specifies the computational model.

\section*{Disclosure of generative AI use}
Our designed agent framework including GPT-Astra and Gemini-Neon assisted with writing and revising the paper from the authors' mathematical manuscripts, developing and checking proofs including the logical and graph consequences, the comparison of representations and the alternative finite-difference proof, checking references, preparing the Lean supplement and typesetting the paper.
\label{sec:bodyend}
\clearpage
\bibliographystyle{plainurl}
\bibliography{references}
\clearpage
\appendix
\section{Coordinate calculations for the group construction}\label{app:rank}

\subsection{Maps preserving the numbered subspaces}\label{app:normal}

We verify \eqref{eq:normal} for the subspaces in Table~\ref{tab:subspaces}.
All conditions are inclusions, so the calculation also applies to the
endomorphisms in Theorem~\ref{thm:fpc}.

\paragraph*{Diagonal blocks.}
Preserving $kz$ and $V_*$ separates the two summands, with arbitrary
scalar action on $kz$. Preserving $T_i=P_i\oplus Q_i$ and $Q_i$ forces
the restriction to $T_i$ to have matrix
\[
 \begin{pmatrix} B_i&0\\ L_i&C_i'\end{pmatrix}.
\]
On a vector with $P_1,P_i$ entries $(u,u)$ and all other entries zero,
the two output $P$ entries must agree. Thus $B_i=B_1$. The unrestricted
$Q_1,Q_i$ entries in the corresponding graph impose no condition on
$L_1,L_i$. The equality graph on $Q_1,Q_i$ gives $C_i'=C_1'$.
Now apply the two graph conditions for $A_\ell$ to $(u,A_\ell u)$
in the relevant pair of blocks. They yield
\[
 B_1 A_\ell u=A_\ell B_1u,\qquad C_1' A_\ell u=A_\ell C_1'u.
\]
As these identities hold for every $\ell$ and $u$, \eqref{eq:comparison}
forces $B_i=\alpha I$ and $C_i'=\delta I$ for all $i$.

\paragraph*{Shears and the output.}
Equal inputs $(u,v)$ in $T_{2\ell-1}$ and $T_{2\ell}$ must have equal
$Q$ outputs. Cancelling $\delta v$ gives $L_{2\ell-1}=L_{2\ell}=U_\ell'$.
Since $X_0\subseteq U_c$, the image of $(x,0,0)$ is $(Dx,0,Fx)$ with
$\pi F=0$. This proves necessity. Conversely the common scalars preserve
the equality and matrix graphs, including the free $Q$ entries for the
$P$ graphs. The paired blocks have identical action, preserving their
diagonal. On $U_c$ the output has $Q$ entry $\delta q+Fx$ in $\ker\pi$.
The individual blocks $T_i,Q_i$, the separated summands and the two
full-space copies are preserved as well. By \eqref{eq:veta} the resulting
output on the input pattern is
\[
 \pi R_U p_0(x)
 =\sum_{\ell=1}^t\big(A_\ell U_\ell'x-U_\ell'A_\ell x\big)
 =(\partial U)x .
\]
The restriction to $V_*$ is triangular by blocks, so it is invertible
exactly when $D$ is invertible and $\alpha\delta\ne0$.

\subsection{The action on private blocks and the cost of an observation}\label{app:cost}

Take the map $h_U$ used for Lemma~\ref{lem:orbit}. Choose the inclusion
$j_i:k^{\dim U_i}\to\mathcal X$ with columns $u_{ij}$ and a fixed left
inverse $r_i$. Since $N_*(U)=h_U-I$ takes values in $Q$ and kills $Q$,
we have $N_*(U)N_*(U')=0$ for all parameters. Invariance of $U_i$ gives
\[
 \Lambda_i(U)=r_iN_*(U)j_i,\qquad
 j_i\Lambda_i(U)=N_*(U)j_i,\qquad \Lambda_i(U)\Lambda_i(U')=0 .
\]
Here $\Lambda_i(U)$ denotes the increment in the chosen basis of $U_i$.
Write $B=I+\Lambda_i(U)$. Its inverse transpose $B^{-\top}=I-\Lambda_i(U)^\top$
acts on the paired basis of $F_i$. The coefficient matrix of the transformed
$\sum_j u_{ij}\wedge f_{ij}$ is $B(B^{-\top})^\top=I$. Since $H_i$ is
fixed, $C_i$ is preserved. All increments remain linear with pairwise
zero products after negative transposition, because the reversed products
also vanish. Transposing the whole extension to $V$ therefore gives the
claimed properties of $N(U)$.

To verify \eqref{eq:cost}, fix a parameter index $\ell$. On $\mathcal X$
the only changing entry is the $Q$ entry, whose increment at $(x_0,p',q)$ is
\[
 R_U p'+\sigma(\partial U)x_0-R_U p_0(x_0).
\]
The first and third terms each use $U_\ell'$ on two blocks. The middle
term uses it in $A_\ell U_\ell'$ and $U_\ell'A_\ell$. Each of the six
occurrences therefore has the form $M U_\ell' P'$ for fixed maps $M,P'$.
With one input and one output functional fixed, each gives a scalar
$b^\top U_\ell'a=\tr(ab^\top U_\ell')$ with coefficient of rank at most
one. Transposition just exchanges which vectors provide the input and
output functional. Restricting via $r_i,j_i$ absorbs fixed maps into
$M,P'$, so each $F_i$ contributes at most six more such coefficients and
$H_i$ contributes none. Finally, evaluating $\ell_x\partial U$ on a column
adds at most two coefficients for $U_\ell'$. Summing ranks and taking
the maximum over $\ell$ gives $6(1+a_0)+2$, even for a single element
whose input has nonzero components in every private block.

\section{Recovering the multiplication table from the port graph}\label{app:ports}

We verify the structural facts used in Theorems~\ref{thm:graph} and~\ref{thm:upper}. The degrees must distinguish all three roles even in a cell where some of $a,b,ab$ coincide. We use different ports for the three incidences, so such coincidences create neither repeated edges nor loops.

\begin{table}[ht]
\caption{Incidences for the graph of a multiplication table. Each cell contributes $1+3+2+3+4=13$ vertices in addition to the shared element vertices.}\label{tab:ports}
\centering\small
\begin{tabular*}{\linewidth}{@{\extracolsep{\fill}}lllr@{}}
\toprule
Vertex & Count & Neighbors & Degree\\
\midrule
$v_c$ & $M$ & $M$ ports of each role, since $ab=c$ fixes $b$ given $a$ & $3M$\\
$u_{a,b}$ & $M^2$ & Its three ports & $3$\\
$p_{a,b,1}$ & $M^2$ & $u_{a,b},v_a$ and two leaves & $4$\\
$p_{a,b,2}$ & $M^2$ & $u_{a,b},v_b$ and three leaves & $5$\\
$p_{a,b,3}$ & $M^2$ & $u_{a,b},v_{ab}$ and four leaves & $6$\\
Leaf & $9M^2$ & Its own port & $1$\\
\bottomrule
\end{tabular*}
\end{table}

For fixed $c$, the cells $(c,b)$ supply $M$ first ports and $(a,c)$ supply $M$ second ports. The cells $(a,a^{-1}c)$ supply exactly $M$ third ports. These three sets are disjoint even at the identity. Together with Table~\ref{tab:ports} this gives
\[
  n=M+M^2(1+3+2+3+4)=M+13M^2 .
\]
Every vertex reaches an element vertex. Any two distinct element vertices $v_a,v_b$ are linked by the path through $p_{a,b,1},u_{a,b},p_{a,b,2}$. Thus the graph is connected.

For $M>2$ the element degree $3M$ exceeds six. An isomorphism induces a bijection $f$ on elements and preserves the three port types. The first two ports of $u_{a,b}$ determine its image as $u_{f(a),f(b)}$. The element neighbor of the third port is then both $v_{f(ab)}$ and $v_{f(a)f(b)}$. Hence $f$ preserves multiplication. Conversely, any group isomorphism lifts by applying it to the indices and matching the private leaves at corresponding ports. This last choice can be arbitrary.

\subsection{Deriving the table axioms on element vertices}\label{app:portproof}

For the last step of Theorem~\ref{thm:upper} the recovery must take place inside the proof. The following bounded expansions use only permutation, adjacency and nonadjacency axioms. Appendix~\ref{app:words} details how to eliminate the expanded assignments in both systems.

Suppose a proposed vertex assignment pairs different degrees. The smaller degree $d_0$ is at most six. Fix $d_0+1$ distinct neighbors on the larger side. Expand their partners using rows or columns as appropriate. Each partner must be a neighbor on the smaller side and all must be distinct. In every branch a forbidden pair or a collision therefore gives a zero monomial. Eliminating the assignments proves the degree exclusion. Subtracting these exclusions from element rows and columns gives the corresponding sums over elements alone. The conflicts and Boolean equations on those bits are already graph axioms.

Now fix the assignments of $v_a,v_b,v_{ab}$ to $v_{a'},v_{b'},v_{c'}$ with $a'b'\ne c'$. Expand the images of $u_{a,b}$ and its three ports. By the degree exclusions the pair vertex goes to a pair vertex $u_{x,y}$. By adjacency and their distinct degrees, the three ports must go to its respective ports. Their element neighbors force $x=a'$, $y=b'$ and $xy=c'$, a contradiction. Every failed condition thus supplies a proved exclusion or an adjacency conflict. If some assigned elements coincide, repeated bits reduce by Booleanity and inconsistent choices vanish by row or column conflicts. Eliminating the four extra assignments gives the required cell exclusion. Exchanging the two tables and expanding preimages by columns gives the opposite direction. This derives every ordinary table axiom used in Section~\ref{sec:cert} with a bounded number of simultaneous assignments.

\section{Matching upper bounds by generator enumeration}\label{app:enumeration}

\begin{proposition}\label{prop:upper}
For nonisomorphic groups of equal order $m$, put $q=\lceil\log_2 m\rceil$. Ordinary table axioms have PC refutations of degree at most $q+3$ over any field and real SOS refutations of degree at most $2(q+3)$. Both use at most $m^{O(\log m)}$ explicit monomials.
\end{proposition}

Put $D'=q+3$. We give the SOS argument directly to track the monomials in the representation of Section~\ref{sec:systems}, consistent with the PC simulation in~\cite{Berkholz2018}.

\subsection{Propagating generator images in PC}

Choose generators $a_1,\ldots,a_\ell$ of the first group by repeatedly choosing a point outside the subgroup generated so far. Each step at least doubles its order, hence $\ell\le q$. For a choice of images $b_1,\ldots,b_\ell$, let
\[
                  M=\prod_{i=1}^\ell X_{a_i,b_i}.
\]
List the generators first and then list each other element as a product of two earlier elements. This is possible because inverses in a finite group are positive powers. Evaluate the recorded products in the target, starting with the chosen images, and denote the prediction at $a$ by $b_a$.

For each $w\ne b_a$ derive $MX_{a,w}=0$. On generators this is a row conflict times the remaining factors of $M$. If $a=uv$ is a recorded product, the two row sums give
\[
 MX_{a,w}=\sum_{y,z} MX_{a,w}X_{u,y}X_{v,z}.
\]
Use the row for $u$ first, then the row for $v$ on each term, deriving these equalities by multiplying the corresponding row equations one variable at a time. When $y\ne b_u$ or $z\ne b_v$, the term is a multiple of a previously derived zero. Otherwise $yz=b_a\ne w$ and the product axiom kills it. Repeated factors are harmless since the degree, even before reduction, is at most $\ell+3$. The row for $a$ now yields $MX_{a,b_a}=M$.

The predictions either collide or fail on some product, since a bijective homomorphism would be an isomorphism. Expand $M$ by the two or three rows witnessing that failure. Incorrect predictions vanish as above, and the remaining term vanishes by a column conflict or a product axiom. This proves $M=0$. Sum out the last generator image using its row equation times the prefix monomial, and repeat to obtain $1=0$. Each of at most $m^q$ branches uses polynomially many terms and degree at most $D'$.

\subsection{Conditioning a real pseudoexpectation}

An iteration of the preceding PC proof need not give the same degree bound for a static identity. We show that a failure of SOS at degree $2D'$ would allow a consistent assignment to the entire table.

\paragraph*{Separation in bounded degree.}
Take the space of polynomials of degree at most $2D'$ modulo the linear span of all axiom multiples of product degree at most $2D'$. Let $C$ be the image there of sums of squares of polynomials of degree at most $D'$. If $-1\in C$, lifting gives the required identity. Otherwise the quotient is nonzero and $1$ is an interior point of $C$.

Indeed let $v$ list all monomials of degree at most $D'$. Boolean reduction gives
$u^2+(1-u)^2=1$ in the quotient for every $u$ in $v$, using degree at most $2D'$. Averaging these identities gives a positive definite Gram matrix for $1$ because the first squares alone contribute a positive multiple of the identity. The linear map sending a symmetric matrix $P$ to the class of $v^\top P v$ is onto, since every monomial of degree at most $2D'$ is a product of two entries of $v$. An onto linear map in finite dimensions is open, proving the interior claim.

Separate $-1$ from the open interior of $C$ by a nonzero linear functional. Orient the functional to take larger values on the interior. Scaling interior points by arbitrary positive factors gives nonnegativity there, hence on $C$ by approximation with interior points. The functional is strictly positive at $1$, since it is nonzero and $1$ is interior. Normalize and lift to a functional $\mathbb E$ that sends $1$ to $1$, kills the allowed axiom multiples and is nonnegative on the specified squares.

\paragraph*{Conditioning and propagation.}
Each generator assignment has weight $\mathbb E M=\mathbb E M^2\ge0$. These weights sum to one by successive row sums. Choose $M$ of positive weight and define
\[
         \mathbb E_M f=\frac{\mathbb E(Mf)}{\mathbb E M}
                   \qquad (\deg f\le6).
\]
This normalized functional kills all axiom multiples of degree at most six, since $\ell+6\le2D'$. For $\deg f\le3$, Boolean reduction gives $\mathbb E(Mf^2)=\mathbb E((Mf)^2)\ge0$ using degree at most $2\ell+6\le2D'$. Each generator bit chosen by $M$ has conditional expectation one.

For a bit or its complement $Y$ of conditional expectation zero, Booleanity gives $\mathbb E_M Y^2=0$. Cauchy--Schwarz for $(f,g)\mapsto\mathbb E_M(fg)$ through degree three implies $\mathbb E_M(YZ)=0$ for any product $Z$ of at most two bits. In a row with a bit of expectation one all others have expectation zero, by nonnegativity and the row sum. Hence for a recorded product $a=uv$ and $w\ne b_a$, expanding the two factor rows gives
\[
 \mathbb E_M X_{a,w}
   =\sum_{y,z}\mathbb E_M(X_{a,w}X_{u,y}X_{v,z})
   =\mathbb E_M(X_{a,w}X_{u,b_u}X_{v,b_v})=0 .
\]
The last step uses the wrong product axiom. The predicted bit has expectation one, completing the induction. A product of up to three predicted bits also has expectation one, by dropping their zero-expectation complements successively. A collision or failed product gives such a product with expectation zero. This contradiction proves $-1\in C$.

Finally, degree at most $2D'$ in $m^2$ variables allows only $m^{O(\log m)}$ distinct monomials. Gram decomposition needs at most as many squares as entries in $v$. This bounds the explicit monomial count and makes no claim about bit lengths of real coefficients.

\section{Derivations from the permutation axioms}\label{app:cert}

This appendix supplies the local derivations and verification bounds used in Section~\ref{sec:cert}. We use $m$ for the size of a parent table or graph, even when the proof has restricted attention to a subgroup. All exclusions below use the ordinary axioms of Section~\ref{sec:systems}.

\subsection{Eliminating assignments and testing words}\label{app:words}

Fix a guard $G$ and a partial assignment monomial $M$. Derive
\[
 GM\Big(\sum_b X_{a,b}-1\Big)=0
\]
by multiplying the row axiom by the factors of $GM$. Subtract each proved zero term $GMX_{a,b}$ in turn. If all terms are excluded this yields $GM=0$ after negation. The same derivation uses a column when the target is fixed. With several choices, eliminate the innermost choice first. Each partial sum is a monomial times an affine form. An affine form has width two by retaining a constant and a running sum.

For a word in a group, fix the intermediate products in one table and expand the partners of these elements in the other table. A wrong multiplication is a forbidden cell. Different partners for one element violate a row or column conflict, as do coincident partners for distinct elements. Repeated copies of an assignment reduce by Booleanity. The identity is the unique solution of $x^2=x$, and the inverse of $x$ is the unique $y$ satisfying $xy=1$. This implements equality and inequality tests on fixed words. To disprove a universal condition on one side, choose a counterexample there and expand its partner. A branch violating an earlier exclusion closes by multiplying that line by the remaining assignment bits.

If a guard enforces two-way membership in $H,H'$, subtract the exclusions outside $H'$ from a guarded row for $a\in H$ and those outside $H$ from a guarded column for $b\in H'$. This gives both subgroup sum axioms. The subgroup conflicts and product exclusions are parent axioms multiplied by $G$. The same subtraction recovers the element sums after the degree tests in Theorem~\ref{thm:upper}.

With at most $c$ simultaneous assignments, including the guard and intermediate values, the enumeration has at most $m^c$ leaves. For fixed $c$ it takes $m^{c+O(1)}$ operations. PC multiplies by one bit at a time, using degree $O(c+1)$. In Boolean ROABP the partial sums above have width at most two, independent of the number of branches.

\subsection{Certifying the private directions}

\begin{lemma}\label{lem:certified}
Under a guard matching the two tables $\widehat G_0,\widehat G_1$, all assignments failing membership in any corresponding $D_i$ or $D_{\rm lab}$ of \eqref{eq:directions}, in either direction, have guarded exclusions. For fixed $p$ and $a_0$ the derivations have polynomial size, constant PC degree and constant Boolean ROABP width.
\end{lemma}
\begin{proof}
First exclude a central element paired with a noncentral one. Choose an element failing to commute on the noncentral side. Every partner contradicts the word test for commutation. This argument includes tables with extra elementary abelian central factors.

\paragraph*{Testing a central line.}
Assume in addition that $c$ is paired with $c'$, both nonidentity central elements. For a membership mismatch in $J_c,J_{c'}$, the nonmember has a commutator with some witness outside the relevant line. Expand the witness's partner. On the member side the commutator is a power of the chosen central element. The equality to this power fails on the other side. All exponents can be tested using words of bounded length since $p$ is fixed.

\paragraph*{Testing the rank.}
If $r(c)\ne r(c')$, interchange sides if necessary so $r(c)=2i>r(c')$. Lift a basis modulo the radical of the alternating form on $J_c/Z$ to elements $w_1,\ldots,w_{2i}$ of $J_c$. The matrix $(d_{uv})$ given by
\[
 [w_u,w_v]=c^{d_{uv}},\qquad d_{uv}\in\F_p,
\]
is nonsingular. Expand the partners of all $2i$ elements. Those outside $J_{c'}$ are already excluded. For the others, the matrix of commutators in units of $c'$ has rank at most $r(c')$, since it is a pullback of the form on $J_{c'}/Z'$. Some entry differs. Testing that one power equality closes the branch. These matrices are evaluated on the fixed tables at the chosen elements. Only the word tests enter the proof. There are at most $2a_0=402$ rank witnesses for the eighteen-matrix family.

\paragraph*{Removing the extra assignment.}
By \eqref{eq:private}, each positive rank specifies exactly one central line. Thus each $kc_i$ corresponds to its namesake, including the identity by the idempotent test. For a proposed mismatch in $J_i$, expand the image of $c_i$. Every remaining image generates the corresponding line, so the first test excludes the mismatch on every branch. Summing removes the extra assignment. For $Z_0$ start with the identity subgroup and successively multiply by $\langle c_j\rangle$ for $j=1,\ldots,a_0$. At each step fix a decomposition of a member into the two factors and expand only their partners. The previously certified membership exclusions force the product to lie in the corresponding subgroup. This gives the exclusions in both directions at the next step without retaining the earlier choices.

\paragraph*{Recovering the required subgroups.}
For a mismatch of centralizers of $J_i$, use a noncommuting witness in $J_i$. Its partners either violate the established $J_i$ exclusion or fail the commutation test. For a member of $C_{\widehat G_\eta}(J_i)J_i$, fix a decomposition into the two factors and expand their partners. Every surviving product belongs to the corresponding subgroup, proving the $D_i$ exclusions. For a nonmember of $D_{\rm lab}$ choose a witness with commutator outside $Z_0$. Testing its partner against the established $Z_0$ exclusions gives the contradiction. All tests work in both directions by exchanging rows and columns. The bounds now follow from Appendix~\ref{app:words}.
\end{proof}

\subsection{Substituting bits in a residue test}\label{app:substitute}

For an initial row of Lemma~\ref{lem:extension}, fix partners of its at most three source elements with assignment product $M$. If any partner violates an exclusion or a multiplication cell, multiply the corresponding zero line by the remaining assignments and $1-A_\Lambda$. Otherwise the chosen partners give residue zero. We derive this fact as an equation in the proof system.

Within each selected row set the chosen bit to one and the others to zero. For each such bit $X_i$ with prescribed value $c_i$, Booleanity or a row conflict gives $GM(X_i-c_i)=0$. Write $A$ for the current test with earlier substitutions made. On the entire cube,
\[
 A-A|_{X_i=c_i}=(X_i-c_i)\big(A|_{X_i=1}-A|_{X_i=0}\big).
\]
Indeed, the two sides agree separately for $X_i=0$ and $X_i=1$. Fixing a bit uses the prescribed transition at both bit values, preserving order and width. Multiply the zero line by the parenthesized difference. Summing the resulting guarded differences keeps only the original and current tests, each of width $p$. At the end the current test is one. Negating gives $GM(1-A_\Lambda)=0$.

Eliminate $M$ as in Appendix~\ref{app:words}, carrying the common multiplier $1-A_\Lambda$ through the sum equations. This costs at most a factor $p+1$ in width. For the final row of Lemma~\ref{lem:extension}, take $M=X_{a,b}$. The final test is then zero because $\lambda_0(\pi'(b))\ne0$. The same differences give $GX_{a,b}A_\Lambda=0$.

\subsection{Verification and bit length}\label{app:bits}

For each inference in Section~\ref{sec:cert}, construct the indicated sum or product and compare it with the claimed line by the reachable span test. At a layer, applying both matrices to a basis of the preceding span generates the next span by linearity. Only polynomially many field operations are needed. Over $\mathbb Q$ keep a basis of actual reachable rows by selecting independent candidates with exact elimination. Clearing denominators separately within each layer gives a common denominator for all paths of a given length. The bit length of each scaled path product is bounded by the sum of layer encoding lengths up to a constant factor. Summing paths adds at most the sum of the logarithms of the widths, up to rounding. Thus the basis candidates have polynomial bit length, and exact rank tests take polynomial time.

The constructed lines and multipliers use width $O(p^3)$ and can use entries $0,\pm1$. For example, a sum concatenates start rows, uses block diagonal transitions and stacks final columns. Negation changes the sign of the start row. With at most $m^2$ layers, listing both matrices per layer, variable names and polynomially bounded proof addresses costs $O(m^2p^6\log(m+2))$ bits per line for fixed field and modulus. Each linear combination needs linearly many additions in its length. The initial assignment expansions have bounded depth and each substitution processes at most $m^2$ bits. This yields the polynomial bit bound in Theorem~\ref{thm:upper}.

\clearpage
\section{An alternative rank test by finite differences}\label{app:diff}

The proof of Lemma~\ref{lem:certified} tests a whole Gram matrix at once. We give an additional derivation that eliminates one direction at a time. It uses the same permutation axioms and is independent of the Gram matrix argument. The proof of Theorem~\ref{thm:upper} does not require this refinement.

\begin{proposition}\label{prop:diff}
Under the guard matching $c$ with $c'$ in Lemma~\ref{lem:certified}, unequal ranks yield a contradiction with polynomially many steps. After the membership tests below, the rank comparison uses one temporary image and expands at most two further rows at a time. For a guard of degree $g$ the additional PC steps have degree at most $g+3$ in characteristic $p$. Over any fixed prime field the Boolean ROABP steps have width $O(p^3)$ in the prescribed order.
\end{proposition}
\begin{proof}
Let $G$ include the assignment $c\mapsto c'$ and any outer guard. Write
\[
 J=J_c,\quad R=Z(J),\quad V=J/R,\qquad
 J'=J_{c'},\quad R'=Z(J'),\quad V'=J'/R'.
\]
Membership in $J,J'$ is certified in both directions by the central line test of Lemma~\ref{lem:certified}. For a mismatch of $R,R'$ use a noncommuting witness inside the appropriate subgroup. Its partner must belong to the opposite subgroup, and the word test for commutation fails. This uses no comparison of ranks. The radical of the commutator form on $J/Z$ is $R/Z$, where $Z$ is the center of the parent $p$-group. Thus $V,V'$ are elementary abelian of dimensions $r(c),r(c')$. Reverse the tables and use columns if necessary so that $r=\dim V>r'=\dim V'$.

\paragraph*{One translation.}
Use bars for quotient maps. For a function $f\colon V'\to k=\F_p$ form the vector of linear expressions
\[
 (P f)(x)=\sum_{y\in J'} f(\bar y) X_{x,y}\qquad (x\in J).
\]
Write $\nabla_h u(x)=u(xh)-u(x)$ on $J$ and $\nabla_v f(z)=f(z+v)-f(z)$ on $V'$. For $h\in J$, under the temporary guard $GX_{h,b}$ with $b\in J'$, we can derive
\begin{equation}\label{eq:stepdiff}
        (\nabla_h P f)(x)=(P\nabla_{\bar b}f)(x)\qquad(x\in J).
\end{equation}
Indeed expand the assignments of $x,xh$ to $y,z$. Membership failures and $z\ne yb$ are excluded. On each remaining branch $f(\bar z)=f(\bar y+\bar b)$. Subtracting $(P f)(x)$ gives \eqref{eq:stepdiff}. In PC this argument expands a linear row by the missing row sums as in Lemma~\ref{lem:extension}. With the guard, the degree is at most $g+3$. Coincident sources use just one row and Boolean reduction. In Boolean ROABP we derive the zero-residue test of the difference of the two sides by Appendix~\ref{app:substitute}. All coefficients in $k$ are residue labels when the proof field has different characteristic.

\paragraph*{Fixing the directions.}
Choose lifts of a basis of $V$ to $J$, listing each lift $p-1$ times in succession as $h_1,\ldots,h_L$, where $L=(p-1)r$. On functions on $V'$ form
\[
 \mathcal F_0=\langle 1_{\{0\}}\rangle,\qquad
 \mathcal F_{i+1}=\langle\nabla_v f:v\in V',\ f\in\mathcal F_i\rangle_k .
\]
In coordinates the starting indicator equals $\prod_{j=1}^{r'}(1-z_j^{p-1})$, with the empty product equal to one. Translation minus the identity lowers total degree by at least one on every nonconstant polynomial, since the highest homogeneous terms cancel. It kills constants. Hence $\mathcal F_L=0$ because $L>(p-1)r'$.

\paragraph*{Eliminating the temporary image.}
Set $S_L=I$ on functions on $J$ and $S_i=S_{i+1}\nabla_{h_{i+1}}$ in decreasing order of $i$. These operators act on row indices. We never commute translations on $J$. Working backwards from $i=L$, derive under $G$ the rows
\begin{equation}\label{eq:diffrows}
                    (S_i P f)(x)=0
        \qquad(x\in J,\ f\text{ in a chosen basis of }\mathcal F_i).
\end{equation}
The last space is zero, so the induction starts with no rows. At stage $i$ fix $f,x$ and set $h=h_{i+1}$. For each $b\in J'$ use \eqref{eq:stepdiff} for all source indices with the same temporary guard $GX_{h,b}$. Combine these equations with the coefficients of row $x$ of $S_{i+1}$. The result is
\[
           (S_i P f)(x)=(S_{i+1}P\nabla_{\bar b} f)(x).
\]
The right side vanishes by expressing $\nabla_{\bar b} f$ in the next basis and using \eqref{eq:diffrows} at $i+1$. Those rows already hold under $G$, so one multiplication by $X_{h,b}$ suffices to use them here. For $b\notin J'$ the membership exclusion closes the branch.

The left side $\Lambda=(S_i P f)(x)$ is independent of $b$. In PC sum the guarded conclusions and use the row for $h$ multiplied by $G\Lambda$, expanding this linear multiplier term by term. In Boolean ROABP perform every combination of residue rows by the addition rule in Lemma~\ref{lem:extension}. When eliminating $b$, each partial sum has the form
\[
              G(1-A_\Lambda)\sum_{b\in B}X_{h,b}
\]
for a set $B$ of remaining images. Its width is at most $2(p+1)$, using a single affine sum. Thus the step ends with guard $G$ alone in both systems. Combining rows takes width $O(p^3)$, and elimination adds no layer of nested choices to the next step.

\paragraph*{The contradiction and the cost.}
For $f=1_{\{0\}}$, the row $(P f)(x)$ is the sum over $R'$. The two-way exclusions for $R,R'$ and the row sum give $(P f)(x)=1_R(x)$ under $G$, using the same one-row substitution for residue tests. Combine these rows with row $x$ of $S_0$. By \eqref{eq:diffrows} we obtain $(S_0 1_R)(x)=0$.

Now $1_R$ is the pullback of the zero indicator on $V$, where translations commute. In $k[t]$ we have $(t-1)^{p-1}=1+t+\cdots+t^{p-1}$ by factoring $t^p-1$. Thus for each basis direction the $p-1$ repeated differences sum the translations by all its scalar multiples. Their product sums the translations by every vector of $V$ exactly once. Applied to the zero indicator this gives the constant one. Consequently the last row excludes $G$, since the residue test for the constant one also vanishes identically.

For a parent table of order $m$, compute each $S_i$ as a matrix on $|J|\le m$ indices by the indicated recurrence. Each $\mathcal F_i$ has a basis of at most $|V'|\le m$ functions. Take all differences of the previous basis in the $|V'|$ directions and retain a basis by elimination. At each of the $L\le(p-1)\log_p m$ stages we use only polynomially many choices of a basis function, row index and temporary image. All linear combinations have polynomial length, and earlier rows are reused after removing the temporary guard. This accounts for every stage without expanding either the product of differences or a tuple of $r$ images. The bit bound follows from Appendix~\ref{app:bits}.
\end{proof}

\clearpage
\section{Guide to the Lean formalization}\label{app:lean}

The index in \texttt{lean/Guide.md} links each numbered result to its proof files. With Lean and Mathlib 4.36.0, import \texttt{Proof} and open \texttt{PersistentTrace}. For Table~\ref{tab:results}, start with \texttt{Paper.class\_two} and \texttt{Paper.all\_fields} in \texttt{Proof/Paper.lean}. Both choose arbitrarily large pairs before the proof field and variable order are fixed. The first pair agrees on all infinitary counting sentences within a prescribed variable bound.

\paragraph*{From matrices to colors.}
Starting from the finite count, \texttt{Radius.eight} chooses one tuple for all eligible radii. In the presentation on $L=\im\Delta$, the diagonal sum generates the image of $D_s\to D_v$ and vanishes at radius $d$. For example, $s=2$ and $v=64$ work for $d\ge3073$. The group proof builds one bijection for all replacements. For groups and the Latin square graphs of Corollary~\ref{cor:latin}, \texttt{Game.WL} proves the recursive criterion equivalent to equality of color histograms.

\paragraph*{One table.}
The executable test uses the dual of the recovered quotient. Theorems \texttt{Logic.small\_test} and \texttt{Logic.full\_test} fix the tag indices and bound table and field operations. The proof of \texttt{Logic.ordinary\_separation} treats fixed points and counting directly on groups of class two and exponent $p$. A second proof translates sentences on finite groups semantically into infinitary counting formulas with a fixed number of variables.

\paragraph*{From restrictions to refutations.}
For $d=8192e$ and fixed $Z$, a monomial of cost above $s$ survives with probability at most $p^{-16e^2}$ over $U^0$. Lean proves this by counting, then takes a union over $Z$ and the charged monomials. The record \texttt{Results.TwoPrimes} combines the layers and their port graphs. The polynomial axioms retain repeated factors in forbidden products. For explicit real SOS, \texttt{Moments.gram\_upper} proves the interior claim of Appendix~\ref{app:enumeration} on the quotient, separates the cone, conditions on generator images and bounds the number of squares.

Both rank tests start from the original axioms. Appendix~\ref{app:diff} avoids enumerating $402$ partners. At the stated width and line limit, \texttt{Separation.all\_fields} compares each accepted file with its sparse expansion. The monomial lower bound covers sparse proofs of any length. The verifier generates the equations from the input. In \texttt{ExamplesGraph.lean}, a $14$-line proof distinguishes $K_2$ from two isolated vertices in two orders. On two copies of $K_2$ the verifier rejects it.

\paragraph*{Reproduction and scope.}
From \texttt{lean/}, run \texttt{lake build}, then \texttt{lake env lean Audit.lean}. The audit checks all library declarations for transitive dependencies outside \texttt{propext}, \texttt{Classical.choice} and \texttt{Quot.sound}. The command \verb|python3 check.py --hashes| also verifies the file digests and runs three examples. The bounds cover proof bits, field operations, zero tests and rational operand sizes. Machine running time and the bit length of arbitrary real SOS coefficients lie outside this model.

\end{document}